# Late-time OTOCs of circuits with non-Abelian symmetries

Yevgen Kotukh

Department of Information Technology, Yevhenii Bereznyak Military Academy, Kyiv, Ukraine

**Abstract**

Gharibyan *et al.* recently derived closed forms for the late-time out-of-time-order correlators (OTOCs) of charge-conserving random circuits and used them to benchmark a trapped-ion experiment. We extend the theory to arbitrary compact symmetry groups, where single-site operators are no longer symmetric and sectors carry non-trivial representations. For unitaries that are Haar random within each symmetry sector we prove an exact formula for the four-point OTOC of arbitrary operators in an arbitrary state. Its structure is that of free probability with amalgamation over the algebra $\mathcal{D}$ generated by the symmetry: to leading order in the sector multiplicities, the Heisenberg-evolved operator is free from the measured operator over $\mathcal{D}$, which gives a non-crossing expansion for OTOCs of every order. We bound its error uniformly in the number of sectors, and we show that the OTOC of a single unitary of the ensemble concentrates around the average. The expansion reproduces the known $U(1)$ results. For $SU(2)$-symmetric circuits on $N$ spin-$1/2$ sites the four-point OTOC is an explicit polynomial in the collective spin with an explicit remainder, which yields closed forms for bit strings and the infinite-temperature values $2/N$, $1/N$ and $4/N^2$ for Pauli–Pauli, Pauli–exchange and exchange–exchange pairs, the last two sharpening lower bounds of Li *et al.* As $N \to \infty$ the leading-order OTOC of order $2k$ becomes a moment of the product of two free symmetries whose means are the components of the polarisation along the two operator axes; we give this moment in closed form for all $k$ and show that it tends to a non-zero limit as $k \to \infty$. We prove that it is the limit of the OTOC itself for every $k$, with an error of order $1/N$, for product states with a finite fraction of spins in each direction. For finite groups the late-time signal is exponentially small in $N$. Relative phases between sectors do not affect the mean, so local $SU(2)$-symmetric gates suffice, which we confirm numerically. Monte Carlo simulations for up to ten qubits confirm the exact formula and agree with the leading-order ones to within 0.014. Within a sector state-vector cost model, a non-Abelian symmetry changes the classical cost only by a polynomial factor relative to charge conservation at the same polarisation.

## Introduction

Out-of-time-order correlators measure how a local perturbation spreads under unitary dynamics [3]. Higher-order OTOCs of random circuits are sensitive to interference between many operator paths, and their measurement on quantum processors is pursued as a route to verifiable quantum advantage [1]. Such experiments run on noisy devices without error correction, whose limits in scale and noise are reviewed in Ref. [29]. In systems with a conserved charge the late-time OTOC does not vanish: its residual value depends on the charge sector [4, 5, 6]. Gharibyan *et al.* [1] turned this into a quantitative tool. For circuits that are Haar random within each charge sector of a $U(1)$ symmetry they derived exact closed forms for the second- and fourth-order OTOCs of bit strings and used them to benchmark an experiment with $N = 64$ qubits, whose classical simulation by sector state vectors was estimated to need $4.3$ PB of memory.

Charge conservation is the simplest symmetry. Their analysis leaves open what happens for other conservation laws. For a non-Abelian group three things change: no single-site operator is symmetric, so both the measured and the butterfly operator move between sectors; the sectors carry irreducible representations of dimension larger than one, the feature that also obstructs quantum Fourier sampling for non-Abelian hidden-subgroup problems [30]; and bit strings are not confined to one sector. The closest earlier result is that of Li *et al.* [2], who proved polynomial lower bounds on the infinite-temperature four-point OTOC of $SU(d)$-symmetric random unitaries and left the case of single-site operators open. The randomness that unentangled initial states can reach under $SU(2)$-symmetric dynamics has been studied [7], and the eigenstate thermalisation hypothesis has a non-Abelian version [8]. We are not aware of exact late-time OTOCs in a symmetry sector of a non-Abelian group.

Independently, a line of work describes late-time multi-point correlators by free probability: Haar-rotated operators become free from fixed ones, and OTOCs are free cumulants [10, 11, 12, 13, 14]. Symmetries have not been built into this description. This paper does so, and the result is short to state: *the symmetry algebra plays the role of the scalars*. Freeness holds with amalgamation over the algebra generated by the symmetry operators.

## Results

*An exact second-order formula* (Theorem 1). For any compact group, any operators and any state, the sector-wise Haar average of the four-point OTOC is a three-term expression in the conditional expectation onto the symmetry algebra, plus a block-diagonal remainder bounded by $4 \parallel A \parallel\parallel B \parallel^2 / \left(m_\lambda^2 - 1\right)$ in the sector with multiplicity $m_\lambda$.

*All orders at leading order* (Theorem 2). OTOCs of order $2k$ are given by a non-crossing expansion with cumulants valued in the symmetry algebra. The error is of second order in the inverse multiplicities, with a bound that does not depend on the number of sectors. For $U(1)$ the expansion reproduces the exact formulas of Ref. [1] with errors of order $m^{-2}$.

*Concentration* (Theorem 3). For every order, group and state the OTOC of a single unitary of the ensemble deviates from the average by more than $t\,\sigma_k$ with probability at most $2e^{-t^2/2}$, where $\sigma_k \leq \sqrt{96}\,k \left(\sum_\lambda w_\lambda^2 / m_\lambda\right)^{1/2}$ and $w_\lambda$ is the weight of the state near the sector $\lambda$; this extends the self-averaging shown for $U(1)$ at second order in Ref. [1].

*$SU(2)$* (Section 5). The second-order OTOC is an explicit polynomial in the collective spin with an explicit remainder (Theorem 4); this gives closed forms for bit strings and the infinite-temperature residual values $2/N$, $1/N$, $4/N^2$, the last two sharpening the lower bounds $\Omega\left(N^{-3/2}\right)$ and $\Omega(N^{-3})$ of Ref. [2]. For large $N$ and product states with a finite fraction of spins in each direction, the OTOC of any order converges, with an error of order $1/N$, to a moment of the product of two free symmetries (Proposition 1, Theorem 5); the moment is known in closed form for all $k$ and converges, as $k \to \infty$, to a non-zero value fixed by the polarisation (Theorem 6).

*Finite groups* (Proposition 2). The late-time signal is exponentially small in $N$; charge conservation modulo $n$ behaves like $U(1)$ only for $n \gtrsim \sqrt{N}$.

*Local circuits* (Lemma 2). Relative phases between sectors do not change the mean OTOC, so that gate sets generating the special unitary group of every sector suffice when at most one sector is small; random circuits of two-qubit $SU(2)$-symmetric gates approach the predicted values.

*Signal size and classical cost* (Section 9). The signal is of order one when the polarisation is extensive, with the same trade-off against Hilbert-space dimension as for $U(1)$. In a sector state-vector model the non-Abelian structure changes the memory by at most a polynomial factor, and not at all for bit strings.

**What is and is not claimed.** All numbered statements are proved, in the text or in the appendices. The constants $C_n$ of Theorem 2 and $C$ of Theorem 5 are not evaluated, so these theorems give rates and no numbers at finite $N$; the size of the remainders at finite $N$ is measured numerically. Theorem 3 is an upper bound and is not tight. All statements concern the ensemble that is Haar random within every sector, at late times; that local circuits reach it is shown for the mean, by Lemma 2 and numerically. The classical-cost estimate is restricted to sector state-vector methods. We do not claim that non-Abelian symmetry makes OTOCs a better witness of quantum advantage; within our model it does not change the picture. Table 8 lists the status of each claim.

## Setting and conventions

**Symmetric circuits.** Consider $N$ sites of local dimension $d$ and a compact group $G$ with a unitary representation $r$ on $\mathbb{C}^d$. The group acts on $\mathcal{H} = \left(\mathbb{C}^d\right)^{\otimes N}$ by $R(g) = r(g)^{\otimes N}$, and

$$\mathcal{H} \;\cong\; \oplus_\lambda V_\lambda \otimes M_\lambda, \qquad d_\lambda = \dim V_\lambda, \quad m_\lambda = \dim M_\lambda, \tag{1}$$

where $V_\lambda$ runs over the irreducible representations of $G$ that occur and $M_\lambda$ is the multiplicity space. We call the summands *sectors* and write $P_\lambda$ for their projectors and $X_\lambda = P_\lambda X P_\lambda$. A unitary commutes with all $R(g)$ exactly when it has the form $U = \oplus_\lambda \mathbf{1}_{V_\lambda} \otimes U_\lambda$ with $U_\lambda \in U(m_\lambda)$. We write $\mathcal{U}_G \cong \prod_\lambda U(m_\lambda)$ for this group and $\mathbb{E}$ for the average over its Haar measure, i.e. over independent Haar-random blocks $U_\lambda$. This is the *sector-wise Haar ensemble*; for $G = U(1)$ it is the ensemble of Ref. [1].

**The symmetry algebra.** Let

$$\mathcal{D} \;=\; \mathcal{U}_G{}' \;=\; \oplus_\lambda \mathrm{End}(V_\lambda) \otimes \mathbf{1}_{M_\lambda} \tag{2}$$

be the commutant of the symmetric unitaries, which is the algebra generated by the operators $R(g)$. The first-moment twirl is the trace-preserving conditional expectation onto $\mathcal{D}$:

$$E_{\mathcal{D}}[O] \;:=\; \mathbb{E}\left[UOU^\dagger\right] \;=\; \oplus_\lambda \left(\mathrm{id} \otimes \mathrm{tr}_{M_\lambda}\right)(O_\lambda) \otimes \mathbf{1}_{M_\lambda}, \tag{3}$$

where $\mathrm{tr}_{M_\lambda}$ is the normalised partial trace. It satisfies $E_{\mathcal{D}}[dOd'] = d\, E_{\mathcal{D}}[O]\, d'$ for $d, d' \in \mathcal{D}$. For an operator $B$ we also use the map (completely positive when $B$ is Hermitian)

$$\eta_B(d) \;:=\; E_{\mathcal{D}}[B\, d\, B], \qquad d \in \mathcal{D}. \tag{4}$$

**Correlators.** For operators $A$ (measured) and $B$ (butterfly), a symmetric unitary $U$ and a state $\rho$ we set $W = U^\dagger B U$ and

$$C_\rho^{(2k)}(U) \;=\; \mathrm{Tr}[\rho\, (WA)^{2k}], \qquad k = 1,2,\ldots \tag{5}$$

With $A = Z_M$ and $B = X_B$ on two different qubits this is the convention of Ref. [1]: $k = 1$ is the usual four-point OTOC and $k = 2$ the eight-point one. The *late-time value* is $\mathbb{E}\, C_\rho^{(2k)}$. Throughout, $\|\cdot\|$ is the operator norm.

**Examples.** (i) $G = U(1)$ on qubits with $r(\theta) = \mathrm{diag}\left(1, e^{i\theta}\right)$: the sectors are labelled by the charge $q$, $d_q = 1$, $m_q = \binom{N}{q}$, and $\mathcal{D}$ is spanned by the projectors $P_q$. (ii) $G = SU(2)$ on spin-$1/2$ sites: the sectors are labelled by the total spin $j$, $d_j = 2j + 1$, $m_j = \binom{N}{N/2-j} - \binom{N}{N/2-j-1}$, and $\mathcal{D}$ is generated by the total spin components $S^c = \sum_i \sigma_i^c$. (iii) A finite group, for example $S_3$ acting on a qubit through its two-dimensional irreducible representation.

## Second order

**Theorem 1** (Second-order OTOC, exact)**.** *Let $A$ and $B$ be arbitrary operators on $\mathcal{H}$, $\bar{a} = E_{\mathcal{D}}[A]$ and $\bar{b} = E_{\mathcal{D}}[B]$. Then*

$$\mathbb{E}[WAW] \;=\; \bar{b}\, A\, \bar{b} \;+\; \eta_B(\bar{a}) \;-\; \bar{b}\, \bar{a}\, \bar{b} \;+\; \Delta, \tag{6}$$

*where $\Delta = \oplus_\lambda \Delta_\lambda$ is block diagonal, $\Delta_\lambda = 0$ if $m_\lambda = 1$, and for $m_\lambda \geq 2$*

$$\Delta_\lambda \;=\; \frac{1}{m_\lambda^2-1}\left(\bar b\, A_\lambda\, \bar b + E_{\mathcal{D}}[B_\lambda\, \bar a\, B_\lambda] - \bar b\, \bar a\, \bar b\, P_\lambda - \frac{1}{m_\lambda}\, \Xi_\lambda(A_\lambda)\right). \tag{7}$$

*Here $\Xi_\lambda(Y) = \mathrm{Tr}_{M'}\left[B_\lambda^{(VM')}\, Y^{(VM)}\, B_\lambda^{(VM')}\right]$, where $M'$ is a second copy of $M_\lambda$, $B_\lambda^{(VM')}$ acts on $V_\lambda \otimes M'$ and $Y^{(VM)}$ on $V_\lambda \otimes M_\lambda$. In particular*

$$\| \Delta_\lambda \| \le \frac{4\, \| A \| \| B \|^2}{m_\lambda^2-1}. \tag{8}$$

Consequently, for every state $\rho$,

$$\mathbb{E}\, C_\rho^{(2)} \;=\; \mathrm{Tr}\left[\rho\left(\bar b A \bar b + \eta_B(\bar a) - \bar b \bar a \bar b\right)A\right] \;+\; \mathrm{Tr}[\rho\, \Delta A]. \tag{9}$$

The proof (Appendix A) splits $WAW$ into sector paths. If the intermediate sector differs from the outer one, only first moments of the Haar measure occur and the result is exact with $\Delta = 0$; this is the situation of $U(1)$ with $A = Z_M$, $B = X_B$, where $\bar b = 0$ and (9) is Theorem A.2.1 of Ref. [1]. Paths that stay in one sector need the second moment and give $\Delta_\lambda$. For $SU(2)$ such paths are unavoidable because single-site operators have diagonal blocks.

The three terms of (6) have a simple reading. $\bar b$ is what remains of the butterfly operator after scrambling inside the sectors, $\eta_B(\bar a)$ is the scrambled measured operator carried through one application of $B$, and the last term removes double counting. All three are elements of the algebra generated by $A$ and $\mathcal{D}$.

# All orders: freeness with amalgamation over the symmetry algebra

The structure of (6) is that of operator-valued free probability [15, 16]: to leading order in the multiplicities, $W = U^\dagger B U$ is *free from $A$ with amalgamation over $\mathcal{D}$*. We state the resulting formula in a form that can be evaluated directly.

**$\mathcal{D}$-valued cumulants of $B$.** Let $m_n(d_1, \ldots, d_{n-1}) = E_{\mathcal{D}}[B\, d_1 B\, d_2 \cdots d_{n-1} B]$ for $d_i \in \mathcal{D}$. The cumulants $\kappa_n : \mathcal{D}^{\,n-1} \to \mathcal{D}$ are defined recursively by the moment–cumulant relation over non-crossing partitions [15], which we write by summing over the block $\{i_1 < \cdots < i_s\}$ that contains the first factor:

$$m_n(d_1, \ldots, d_{n-1}) \;=\; \sum_{s=1}^{n} \; \sum_{1=i_1<\cdots<i_s\le n} \kappa_s\,(D_1, \ldots, D_{s-1})\; T, \tag{10}$$

with $D_r = d_{i_r}$ if $i_{r+1} = i_r + 1$ and $D_r = d_{i_r}\, m_{i_{r+1}-i_r-1}\left(d_{i_r+1}, \ldots, d_{i_{r+1}-2}\right) d_{i_{r+1}-1}$ otherwise, and $T = \mathbf{1}$ if $i_s = n$ and $T = d_{i_s}\, m_{n-i_s}\left(d_{i_s+1}, \ldots, d_{n-1}\right)$ otherwise. The first two are $\kappa_1 = \bar b$ and $\kappa_2(d) = \eta_B(d) - \bar b\, d\, \bar b$.

**The free formula.** For operators $g_1, \ldots, g_{n-1}$ define $\Phi_n(g_1, \ldots, g_{n-1})$ by the same recursion with the gaps conditioned on $\mathcal{D}$:

$$\Phi_n(g_1, \ldots, g_{n-1}) \;=\; \sum_{s=1}^{n} \; \sum_{1=i_1<\cdots<i_s\le n} \kappa_s\,(D_1, \ldots, D_{s-1})\; T, \tag{11}$$

where now $D_r = E_{\mathcal{D}}\left[g_{i_r}\right]$ if $i_{r+1} = i_r + 1$ and $D_r = E_{\mathcal{D}}\left[g_{i_r}\, \Phi_{i_{r+1}-i_r-1}\left(g_{i_r+1}, \ldots, g_{i_{r+1}-2}\right) g_{i_{r+1}-1}\right]$ otherwise, and $T = \mathbf{1}$ if $i_s = n$ and $T = g_{i_s}\, \Phi_{n-i_s}\left(g_{i_s+1}, \ldots, g_{n-1}\right)$ otherwise. For $n = 2$ this gives $\Phi_2(g) = \bar b\, g\, \bar b + \kappa_2(E_{\mathcal{D}}[g])$, the leading part of (6).

**Theorem 2** (Leading order at all orders)**.** *Let $n \ge 2$ and let $B, g_1, \ldots, g_{n-1}$ be operators of norm at most one. Call two sectors linked if they coincide or if one of these operators has a non-zero block between* *them. Fix two sectors $\lambda, \lambda'$ and let $\mathcal{N}$ be the set of sectors that can be reached from $\lambda$ in at most $2n-1$ links. Let $\Delta$ be the largest number of sectors linked to a sector of $\mathcal{N}$, and*

$$d = \max_{\mu\in\mathcal{N}} d_\mu, \qquad m_* = \min_{\mu\in\mathcal{N}} m_\mu, \qquad \varrho = \max_{\mu\in\mathcal{N}} \frac{m_\mu}{m_*}. \tag{12}$$

*If $m_* \geq n$, then*

$$\begin{aligned}
\|P_\lambda\big(\mathbb{E}\,[\,W g_1 W g_2 \cdots g_{n-1} W\,] - \Phi_n(g_1, \ldots, g_{n-1})\big)P_{\lambda'}\| \\
\leq \frac{C_n\, \Delta^{2n-2}\, d^{4n-2}\, \varrho^{2n-1}}{m_*^2},
\end{aligned} \tag{13}$$

*where $C_n$ depends only on $n$.*

The bound does not depend on the total number of sectors. An operator whose blocks have norm at most $\varepsilon$, with at most $K$ non-zero blocks in every row and column, has norm at most $K\varepsilon$, so (13) also bounds operator norms on any family of sectors: by $K$ times the largest right-hand side, where $K$ is the number of sectors within $2n-1$ links. In particular, for a fixed finite family of sectors with fixed spaces $V_\lambda$ whose multiplicities grow at bounded ratios, for $\| A \|, \| B \| \leq 1$ and $\min_\lambda m_\lambda \geq 2k$,

$$\mathbb{E}\, C_\rho^{(2k)} = \mathrm{Tr}[\rho\, \Phi_{2k}(A, \ldots, A)\, A] + O\left(\left(\min_\lambda m_\lambda\right)^{-2}\right). \tag{14}$$

For $n = 2$ the statement is Theorem 1 with the explicit remainder $\Delta$. The proof for general $n$ (Appendix B) is the Weingarten argument for asymptotic freeness of Haar-rotated matrices [18, 19, 16], carried out blockwise as in rectangular free probability [20], with the spaces $V_\lambda$ as spectators. Two points need care: a bound on every term of the expansion that is uniform in the number of sectors, and the identification of the leading terms with the nested conditional expectations in (11), for which the normalisations of the different sectors have to match. We also verified this identification by enumerating all leading terms for random operators with several sectors and $n \leq 4$ (agreement to $7 \times 10^{-15}$). The constant $C_n$ is built from bounds on Weingarten functions and is not evaluated, and the powers of $d$ and $\varrho$ are not optimised. The size of the remainder in practice is tested against exact results and Monte Carlo data in Sections 4.2 and 8.

**Corollary 1** (Centred operators give no signal)**.** *If $E_{\mathcal{D}}[A] = 0$ and $E_{\mathcal{D}}[B] = 0$, then $\Phi_n(A, \ldots, A) = 0$ for all $n$, so that all late-time OTOCs vanish to leading order.*

*Proof.* By induction on $n$. $\Phi_1 = \kappa_1 = \bar{b} = 0$. In (11) the term $s = 1$ contains $\kappa_1 = 0$. For $s \geq 2$ each argument $D_r$ is either $E_{\mathcal{D}}[A] = 0$ or $E_{\mathcal{D}}\big[A\, \Phi_j(A, \ldots, A)\, A\big]$ with $j < n$, which vanishes by the induction hypothesis, and $\kappa_s$ is multilinear. ▫

## Fluctuations around the average

The formulas above concern the ensemble average. A single symmetric unitary gives a value close to the average whenever the state has little weight near small sectors.

**Theorem 3** (Concentration)**.** *Let $\| A \|, \| B \| \leq 1$, let $k \geq 1$ and let $X$ be the real or the imaginary part of $C_\rho^{(2k)}(U)$. Call two sectors linked if they coincide or if $A$ or $B$ has a non-zero block between them, and let $w_\lambda = \mathrm{Tr}\big[\rho\, P_{N(\lambda)}\big]$ be the weight of $\rho$ on the set $N(\lambda)$ of sectors that can be reached from $\lambda$ in at most $4k$ links. Then, for $U$ drawn from the sector-wise Haar ensemble,*

$$
\begin{aligned}
\operatorname{Var} X \le \sigma_k^2, \qquad \mathbb{P}(|X - \mathbb{E}X| \ge t) \le 2\exp\left(-\frac{t^2}{2\sigma_k^2}\right), \qquad & \sigma_k^2 \\
= 96\, k^2 \min\left\{\sum_\lambda \frac{w_\lambda^2}{m_\lambda},\ \max_{\lambda:\, w_\lambda > 0} \frac{1}{m_\lambda}\right\}. &
\end{aligned}
\tag{15}
$$

The proof (Appendix D) combines a Lipschitz estimate with the logarithmic Sobolev inequality on the unitary group [27, 28]. Ref. [1] proved that the second-order OTOC of charge-conserving circuits self-averages, with a variance of order $1/m_q$. Theorem 3 gives the same scale, with a cruder constant, for every order, every compact group and every state, together with Gaussian tails. It is an upper bound for the sector-wise Haar ensemble and is useful only when the sectors near the support of the state are large. For the $U(1)$ reference point $N = 64$, $q = 50$ it gives a standard deviation of at most 0.0023 for the fourth-order OTOC. For $SU(2)$ bit strings with $N = 64$ and $14$ spins down it gives $4 \times 10^{-5}$ at second and 0.0048 at fourth order, small compared with the predicted values (Table 6), but 2.4 at sixth order, where the window of $4k$ links already reaches the smallest sectors. For $N \le 17$ the bound exceeds one for every bit string and says nothing; there the Monte Carlo standard deviations are 0.107 ($N = 8$) and 0.058 ($N = 10$) at fourth order. We have no formula for the variance itself.

## Check against the exact $U(1)$ formulas

For $G = U(1)$, $A = Z_M$, $B = X_B$ the late-time values are known exactly for $k = 1,2$ (Theorems A.2.1 and A.2.3 of Ref. [1]). We first reproduced these formulas independently: the reference values for $N = 64$, $q = 50$ are $C^{(4)} = -0.0735$ with diagonal part $-0.5279$ and off-diagonal part $+0.4544$ (published: $-0.07$, $-0.53$, $+0.45$), and a sector-wise Haar Monte Carlo for $N = 8,10$ agrees with the closed forms in all 114 comparisons (largest deviation 2.68 standard errors). We then evaluated $\mathrm{Tr}[\rho\, \Phi_{2k} A]$ numerically for $N = 8$ and $N = 10$ in every sector $1 \le q \le N - 1$ and for both values of $z$. For $k = 1$ the two agree to machine precision. For $k = 2$ the difference is at most $1.1 \times 10^{-3}$ and, multiplied by $m_q^2$, stays below 0.28 in all 32 cases (Table 1). This confirms both the formula (11) and the $m^{-2}$ scale of the remainder in a case with one-dimensional $V_\lambda$.

**Table 1.** Fourth-order OTOC under $U(1)$, $N = 10$: exact value of Ref. [1], leading-order free formula $\mathrm{Tr}[\rho\, \Phi_4 A]$, and their difference multiplied by $m_q^2$. Sectors $q > 5$ follow by symmetry.

| $q$ | $z$ | $m_q$ | exact | free formula | difference | difference $\times\, m_q^2$ |
|---|---|---|---|---|---|---|
| 1 | $+1$ | 10 | 0.697455 | 0.697600 | $1.5 \times 10^{-4}$ | 0.015 |
| 1 | $-1$ | 10 | 0.121202 | 0.121600 | $4.0 \times 10^{-4}$ | 0.040 |
| 2 | $+1$ | 45 | 0.506880 | 0.506880 | $3.3 \times 10^{-7}$ | 0.001 |
| 2 | $-1$ | 45 | $-0.046161$ | $-0.046080$ | $8.1 \times 10^{-5}$ | 0.165 |
| 3 | $+1$ | 120 | 0.315519 | 0.315520 | $1.2 \times 10^{-6}$ | 0.017 |
| 3 | $-1$ | 120 | $-0.110736$ | $-0.110720$ | $1.6 \times 10^{-5}$ | 0.229 |
| 4 | $+1$ | 210 | 0.140798 | 0.140800 | $1.8 \times 10^{-6}$ | 0.078 |
| 4 | $-1$ | 210 | $-0.089605$ | $-0.089600$ | $4.9 \times 10^{-6}$ | 0.217 |
| 5 | $+1$ | 252 | $-0.000002$ | 0.000000 | $2.4 \times 10^{-6}$ | 0.155 |
| 5 | $-1$ | 252 | $-0.000002$ | $-0.000000$ | $2.4 \times 10^{-6}$ | 0.155 |

# $SU(2)$-symmetric circuits: closed forms

From now on $G = SU(2)$ acts on $N$ spin-$1/2$ sites. For unit vectors $a, b \in \mathbb{R}^3$ and two different sites $M \neq B$ we take

$$A = a \cdot \vec{\sigma}_M, \qquad B = b \cdot \vec{\sigma}_B, \qquad S^a = a \cdot \vec{S}, \quad S^b = b \cdot \vec{S}, \quad \vec{S} = \sum_{i=1}^{N} \vec{\sigma}_i. \tag{16}$$

No single-site operator is $SU(2)$-invariant, so, unlike $Z_M$ under $U(1)$, both $A$ and $B$ change the sector.

## Collective form of the conditional expectation

**Lemma 1.** *For every single-site operator* $O_i$, $E_{\mathcal{D}}[O_i] = \frac{1}{N}\sum_{l=1}^{N} O_l$. *In particular* $E_{\mathcal{D}}[\sigma_i^c] = S^c/N$.

*Proof.* Site permutations commute with $R(g)$, so they belong to $\mathcal{U}_G$, and by invariance of the Haar measure $E_{\mathcal{D}}[\pi O \pi^\dagger] = E_{\mathcal{D}}[O]$. Hence $E_{\mathcal{D}}[O_i] = E_{\mathcal{D}}\left[\frac{1}{N}\sum_l O_l\right]$. The sum is a combination of $\mathbf{1}$ and the $S^c$, which lie in $\mathcal{D}$. ▫

The same argument applies to $SU(d)$ acting in its defining representation, where $\frac{1}{N}\sum_l O_l$ is a collective $u(d)$ generator. Lemma 1 says that inside a sector a single site is described by the operator-valued density matrix $\frac{1}{2}\left(\mathbf{1} + \vec{S} \cdot \vec{\sigma}/N\right)$, the microscopic counterpart of the non-Abelian thermal state [9, 8].

## Second order

Using $[S^a, \sigma_B^b] = [\sigma_B^a, \sigma_B^b]$ and Lemma 1 one finds $\eta_B(S^a) = E_{\mathcal{D}}[B S^a B] = (1 - 2/N)S^a + 2(a \cdot b)/N\, S^b$. Theorem 1 then gives

**Theorem 4** (Second-order OTOC under $SU(2)$)**.** *For every state* $\rho$, *with* $\langle X \rangle = \mathrm{Tr}[\rho X]$,

$$\begin{aligned} &\mathbb{E}\, C_\rho^{(2)} \\ &= \frac{\langle S^b A S^b A \rangle}{N^2} + \frac{1}{N}\left\langle \left[ \left(1 - \frac{2}{N}\right) S^a + \frac{2\,(a \cdot b)}{N} S^b \right] A \right\rangle - \frac{\langle S^b S^a S^b A \rangle}{N^3} + \mathrm{Tr}[\rho\, \Delta A]. \end{aligned} \tag{17}$$

*The remainder is explicit. In the sector of spin* $j$ *with* $m_j \geq 2$,

$$\Delta_j = -\frac{v_j}{m_j^2 - 1}\, P_j\, \frac{S^b S^a S^b}{8} \left( \frac{\vec{S} \cdot \vec{\sigma}_M}{2j(j+1)} - \frac{2}{N} \right) P_j, \qquad v_j = \frac{p_+ p_-\,(2j+1)^2}{j^2 (j+1)^2}, \tag{18}$$

*where* $p_\pm = m_{j \pm 1/2}^{(N-1)} / m_j^{(N)}$ *are the probabilities that the remaining* $N - 1$ *spins have total spin* $j \pm 1/2$, *and* $\Delta_j = 0$ *if* $m_j = 1$ *or* $j = 0$.

The first three terms of (17) are exact in $N$. The remainder is at most $4/(m_j^2 - 1)$ per sector, which is exponentially small in $N$ away from the largest spins.

**Corollary 2** (Bit strings)**.** *Let* $\rho$ *be a computational-basis state with magnetisation* $\mu = \frac{1}{N}\sum_i z_i$ *and let* $z = z_M$. *Up to the remainder* $\mathrm{Tr}[\rho \Delta A]$,

$$\text{(L)}\quad A = Z_M,\; B = X_B: \qquad \mathbb{E}\, C^{(2)} = \left(1 - \frac{2}{N}\right)\left[z\mu + \frac{1 - z\mu}{N}\right], \tag{19}$$

$$\text{(T)}\quad A = X_M,\; B = Z_B: \qquad \mathbb{E}\, C^{(2)} = \left(1 - \frac{1}{N}\right)\left[\mu^2 - \frac{2z\mu}{N}\right] + \frac{1}{N}\left(1 - \frac{2}{N}\right), \tag{20}$$

$$\text{(P)}\quad A = Z_M,\; B = Z_B: \qquad \mathbb{E}\, C^{(2)} = \mu^2 + z\mu\,(1 - \mu^2). \tag{21}$$

For comparison, a $U(1)$-symmetric circuit in configuration (L) gives $z\mu(1 - 2/N)$ [1]. Thus an $SU(2)$-symmetric circuit reproduces the $U(1)$ value for bit strings up to a correction $(1 - 2/N)(1 - z\mu)/N$, although a bit string is spread over several spin sectors. Configurations (T) and (P) have no $U(1)$ counterpart: in (T) the signal is $\mu^2$ and does not depend on the measured bit at leading order. The remainder is not negligible for small $N$: over all bit strings with at least one spin down it reaches 0.0026 at $N = 6$ and 0.0005 at $N = 10$ in configurations (L) and (T), and 0.010 at $N = 8$ in configuration (P). The largest values occur for a single spin down, where the state sits in small sectors.

**Corollary 3** (Infinite temperature)**.** *For $\rho = \mathbf{1}/2^N$ and up to the remainder,*

$$\text{Pauli–Pauli, } a \perp b: \qquad \mathbb{E}\, C^{(2)} = \frac{(N - 2)(2N - 1)}{N^3}, \tag{22}$$

$$\text{Pauli–exchange:} \qquad \mathbb{E}\, C^{(2)} = \frac{1}{N} - \frac{4}{3N^2} + \frac{2(3N - 8)}{3N^2(N - 1)} - \frac{2(7N - 12)}{3N^3(N - 1)}, \tag{23}$$

$$\text{exchange–exchange:} \qquad \mathbb{E}\, C^{(2)} = 2\mathrm{tr}[c^2] - \frac{4}{\sqrt{3}}\mathrm{tr}[c^3] - \mathrm{tr}[c^4]. \tag{24}$$

*The leading terms are $2/N$, $1/N$ and $4/N^2$, with relative corrections of order $1/N$. Here the exchange operator is $V = \vec{\sigma}_s \cdot \vec{\sigma}_{s'}/\sqrt{3}$, normalised as in Ref. [2], $c = E_{\mathcal{D}}[V] = \left(\vec{S}^{\,2} - 3N\right)/\left(\sqrt{3}N(N - 1)\right)$, and $\mathrm{tr}$ is the normalised trace, $\mathrm{tr}\left[f\left(\vec{S}^{\,2}\right)\right] = 2^{-N} \sum_j (2j + 1)\, m_j\, f\left(4j(j + 1)\right)$.*

Li *et al.* [2] proved the lower bounds $\Omega\left(N^{-3/2}\right)$ for the Pauli–exchange correlator and $\Omega(N^{-3})$ for the exchange–exchange correlator of qubits and noted that the bounds need not be tight. Equations (23) and (24) give the leading behaviour, $1/N$ and $4/N^2$. At small $N$ the remainder matters for the exchange–exchange pair: it is 29 %, 7 % and 1.7 % of the closed form at $N = 6$, $8$ and $10$. For two single-site Pauli operators, which Ref. [2] left open, the residual value is $2/N$, twice the $U(1)$ value $(N - 2)/N^2$.

## The large-$N$ limit: two free symmetries

At higher orders the cumulants are polynomials in the collective operators $S^c/N$ with coefficients that are rational in $N$. Because $\| [S^c/N, \sigma_i^{c'}] \| \leq 2/N$ and $\| [S^c/N, S^{c'}/N] \| \leq 2/N$, the algebra $\mathcal{D}$ becomes central as $N \to \infty$, and the operator-valued problem reduces to a scalar one.

**Proposition 1** (Classical limit)**.** *For fixed $k$ there are polynomials $c_0^{(k)}, c_1^{(k)}$ in two variables such that*

$$\Phi_{2k}(A, \ldots, A)\, A = c_0^{(k)}\left(S^a/N, S^b/N\right) + c_1^{(k)}\left(S^a/N, S^b/N\right)A + O(1/N) \tag{25}$$

*in operator norm, for any ordering of the non-commuting arguments. The polynomials are those of scalar free probability: if $w$ and $\mathsf{a}$ are free symmetries, $w^2 = \mathsf{a}^2 = 1$, with $\tau(w) = \beta$ and $\tau(\mathsf{a}) = \alpha$, then the conditional expectation of $(w\mathsf{a})^{2k}$ onto the algebra of $\mathsf{a}$ is $c_0^{(k)}(\alpha, \beta) + c_1^{(k)}(\alpha, \beta)\, \mathsf{a}$.*

The proof is given in Appendix C. The constant in the error term grows with $k$ and is largest near full polarisation. In configuration (L), $N$ times the norm of the difference is 2.56–2.59 for $k = 1$ and $N$ from $16$ to $128$; for $k = 2$ it is 3.6, 5.0 and 6.2 at $N = 16$, $32$ and $64$, with the maximum in the most polarised sectors, where it has not yet saturated, and 2.7–2.8 when the sectors in which the other $N - 2$ spins have polarisation above $0.75$ are left out.

Consequently, for a state with sharp collective polarisation $\vec{s} = \langle \vec{S} \rangle / N$, such as a product state of spins pointing along $\pm\hat{n}$, the leading-order value has the limit

$$\mathrm{Tr}[\rho\, \Phi_{2k}(A, \ldots, A)\, A] \;\to\; F_k(z; \alpha, \beta) = c_0^{(k)}(\alpha, \beta) + c_1^{(k)}(\alpha, \beta)\, z, \tag{26}$$

where $\alpha = a \cdot \vec{s}$, $\beta = b \cdot \vec{s}$ and $z = \langle A \rangle$. The charge-conserving case is $\beta = 0$: there $E_{\mathcal{D}}[X_B] = 0$ exactly. Together with the uniform bound of Theorem 2, this shows that $F_k$ is the limit of the OTOC itself.

**Theorem 5** (Large-$N$ limit)**.** *Fix $k \geq 1$ and $\delta > 0$. Let $\rho$ be a product state of $N$ spins pointing along $\pm\hat{n}$, with at least $\delta N$ spins in each direction and magnetisation $\mu$ along $\hat{n}$, and let $A$, $B$ be as in (16). Then*

$$\left| \mathbb{E}\, C_\rho^{(2k)} - F_k(z; \alpha, \beta) \right| \;\leq\; \frac{C}{N}, \qquad \alpha = \mu\, (a \cdot \hat{n}), \quad \beta = \mu\, (b \cdot \hat{n}), \quad z = \langle A \rangle, \tag{27}$$

*with a constant $C$ that depends only on $k$ and $\delta$.*

The proof (Appendix C) has three steps. The weight of such a state on sectors whose multiplicity is not exponentially large in $N$ is itself exponentially small. On the remaining sectors Theorem 2 applies with $\Delta = 3$, $d \leq N + 1$ and a ratio $\varrho$ that is polynomial in $N$, so the remainder is exponentially small. And expectation values of polynomials in $\vec{S}/N$ in product states equal their classical values up to $O(1/N)$. The rate $1/N$ is what the numerical evaluation shows (Section 8). The condition $\delta > 0$ excludes states near the fully polarised one, which sit in sectors of small multiplicity where the remainder of Theorem 4 does not vanish. For $U(1)$ and $k \leq 2$ the corresponding statement follows from the exact formulas of Ref. [1].

**Theorem 6** (All orders)**.** *Let $m_n(\alpha, \beta) = \tau((w\mathsf{a})^n)$ for free symmetries with means $\beta$ and $\alpha$, $|\alpha|, |\beta| < 1$. Then*

$$m_n = \frac{|\alpha + \beta|}{2} + (-1)^n \frac{|\alpha - \beta|}{2} + \frac{1}{\pi} \int_{x_-}^{x_+} T_n(x)\, \frac{\sqrt{(x_+ - x)(x - x_-)}}{1 - x^2}\, dx, \tag{28}$$

*where $x_\pm = -\alpha\beta \pm \sqrt{(1 - \alpha^2)(1 - \beta^2)}$ and $T_n$ is the Chebyshev polynomial, and*

$$F_k(z; \alpha, \beta) = \frac{m_{2k} - \alpha^2 + z\, \alpha\, (1 - m_{2k})}{1 - \alpha^2}. \tag{29}$$

*In particular*

$$F_1 = \beta^2 + z\, \alpha\, (1 - \beta^2), \tag{30}$$

$$\begin{aligned} F_2 &= \beta^2(2 - \beta^2) + \alpha^2(1 - \beta^2)(1 - 5\beta^2) \\ &\quad + z\, \alpha\, (1 - \beta^2)\, (1 - \alpha^2 - \beta^2 + 5\alpha^2\beta^2), \end{aligned} \tag{31}$$

*and*

$$\lim_{k \to \infty} m_{2k} = \max(|\alpha|, |\beta|), \qquad \lim_{k \to \infty} F_k(z; \alpha, 0) = \frac{|\alpha|\, (1 + z\, \mathrm{sgn}\, \alpha)}{1 + |\alpha|}. \tag{32}$$

For $\beta = 0$, (30) and (31) are the large-$N$ limits $z\mu$ and $\mu^2 + z\mu(1 - \mu^2)$ of the $U(1)$ formulas of Ref. [1]; (29) extends them to every order, and (32) shows that the free moments do not decay with the order but converge to a value fixed by the polarisation. By Theorem 5 the same holds for high-order OTOCs when the limit $N \to \infty$ is taken first. The proof (Appendix C) uses the structure of two projections in generic position: on the generic part $w\mathsf{a}$ is a rotation by twice the angle between the projections, and the distribution of that angle for free projections is known [21, 22]. The measure in (28) has atoms of weight $|\alpha \pm \beta|/2$ at $\pm 1$, which carry the $k \to \infty$ limit, and a continuous part whose Fourier coefficients decay.

The same reduction applies to any pair of few-site operators: to leading order in $1/N$ their late-time OTOCs are the mixed moments of two free variables whose individual distributions are those in the single-site state $\frac{1}{2}(\mathbf{1} + \vec{s} \cdot \vec{\sigma})$.

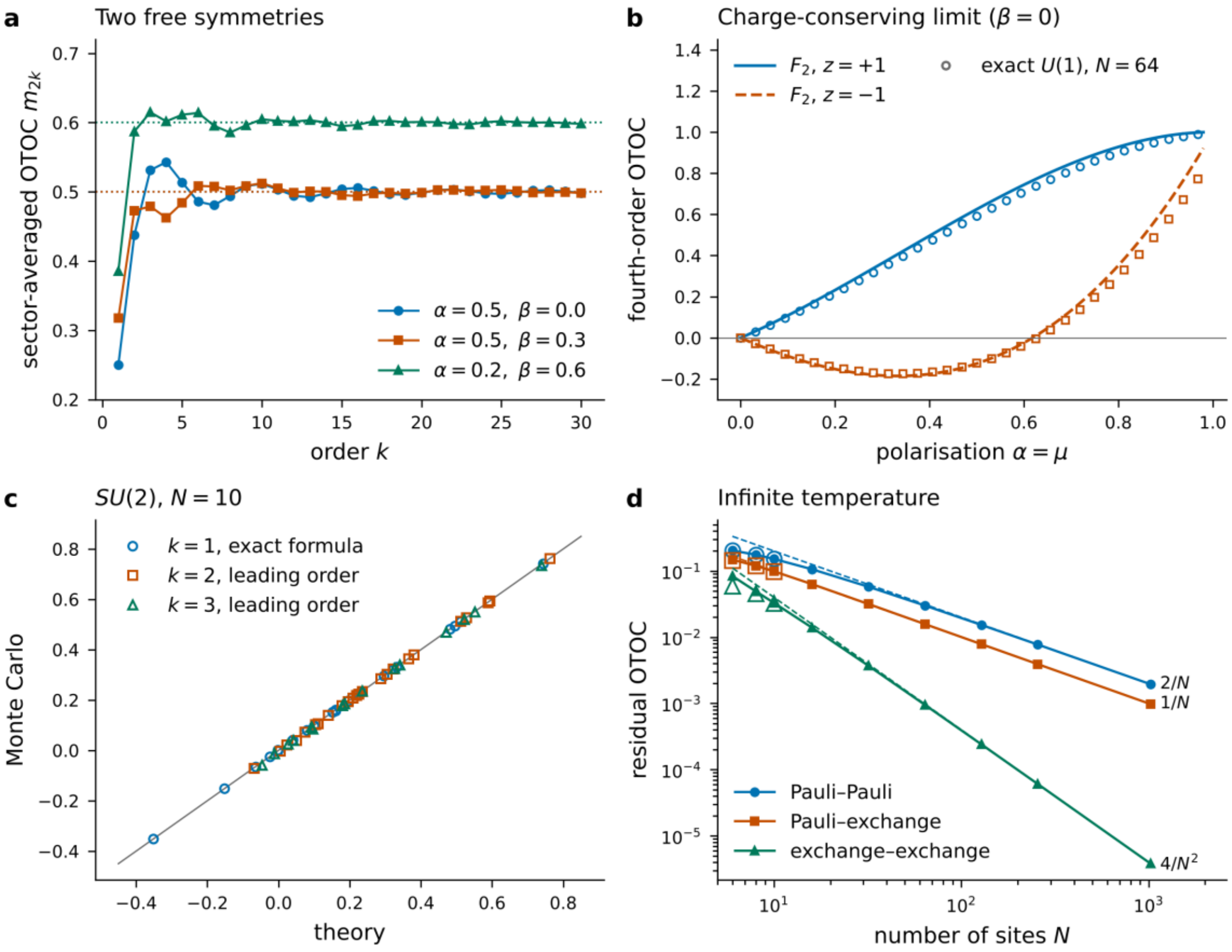

**Figure 1.** Late-time OTOCs from two free symmetries. (a) Sector-averaged moments $m_{2k}(\alpha, \beta)$ against the order $k$ for three polarisations; they converge to $\max(|\alpha|, |\beta|)$ (dotted). (b) State-resolved value $F_2(z; \alpha, 0)$ for $z = \pm 1$ (charge-conserving limit, lines) with the exact $U(1)$ values for $N = 64$ (circles). (c) Monte Carlo against theory for $N = 10$: $k = 1$ exact formula and $k = 2$, $k = 3$ leading-order formula; error bars are smaller than the symbols. (d) Infinite-temperature residual values of Corollary 3 against $N$ with the power laws $2/N$, $1/N$ and $4/N^2$.

## Finite groups: no late-time signal

For a continuous group the number of sectors grows with $N$ and a typical product state sits in sectors with an extensive charge imbalance; this imbalance is what $E_{\mathcal{D}}[A]$ records. A finite group has a bounded number of sectors, each of which looks like the whole space.

**Proposition 2** (Finite groups)**.** *Let $G$ be finite, $Z_r = \{g : r(g) \propto \mathbf{1}\}$, $\theta = \max_{g \notin Z_r} |\chi_r(g)|/d < 1$ and $d_G = \max_\lambda d_\lambda$. For a traceless single-site operator $O_i$ and $|G|\theta^N < |Z_r|$,*

$$\|E_{\mathcal{D}}[O_i]\| \ \leq \ \varepsilon_N \parallel O \parallel, \qquad \varepsilon_N = \frac{d_G \, |G| \, \theta^{N-1}}{|Z_r| - |G| \, \theta^N}. \tag{33}$$

*Consequently, for traceless single-site $A$, $B$ of unit norm and every state, $\left| \mathbb{E}\, C_\rho^{(2)} \right| \leq \varepsilon_N + \varepsilon_N^2 + \varepsilon_N^3 + 4/(m_{\min}^2 - 1)$, where $m_{\min}$ is the smallest multiplicity that is at least $2$.*

All four terms are exponentially small in $N$, since $m_\lambda \geq d_\lambda d^N(|Z_r| - |G|\theta^N)/|G|$. The same conclusion holds at every order: $\Phi_n$ vanishes for centred operators (Corollary 1) and is multilinear in the centred and $\mathcal{D}$-valued parts of $A$ and $B$, so that $\| \Phi_n \| \leq c_n \varepsilon_N$ with a constant $c_n$ that depends only on $n$. For a fixed group the number of sectors and the dimensions $d_\lambda$ are bounded, and so are the ratios of the multiplicities, because $m_\mu \leq d^N/d_\mu$ gives $\varrho \leq |G|/(|Z_r| - |G|\theta^N)$. Hence, once $m_{\min} \geq n$, the remainder of Theorem 2 is of order $m_{\min}^{-2}$. Two examples:

- $\mathbb{Z}_n$ acting on qubits by $r(k) = \mathrm{diag}\left(1, e^{2\pi i k/n}\right)$, i.e. charge conservation modulo $n$: $\theta = \cos(\pi/n)$, so $\varepsilon_N \approx n\, e^{-\pi^2 N/(2n^2)}$. The $U(1)$ signal is recovered only when $n$ exceeds roughly $\sqrt{N}$; for $n > N$ the two symmetries coincide.
- $S_3$ acting on qubits through its two-dimensional representation: $\theta = 1/2$, $\varepsilon_N = 12 \cdot 2^{-(N-1)}/(1 - 6 \cdot 2^{-N})$.

Numerically (Table 2), for $S_3$ the operators $Z_M$ and $X_B$ are exactly centred, because the rotations in the representation are trace-orthogonal to symmetric traceless matrices; the leading-order OTOC then vanishes at every order, the exact second-order value over all bit strings is at most $2.2 \times 10^{-5}$ for $N = 8$, which is the remainder $\Delta$, and a Monte Carlo over the sector-wise Haar ensemble gives a largest $\left|C^{(4)}\right|$ of 0.0031 with standard error 0.0017. The operator $Y_M$ is not centred; its conditional expectation has norm 0.0118 for $N = 8$, below the bound $\varepsilon_N = 0.096$. For $\mathbb{Z}_n$ and $N = 10$ the largest second-order value over bit strings falls from 0.8000 for $n = 12$, where the symmetry is $U(1)$, to 0.1271 for $n = 6$ and 0.0015 for $n = 3$; for $n = 4$ and $n = 2$ it vanishes at this $N$ because of a particle–hole symmetry of the sectors.

**Table 2.** Finite groups on qubits, $A = Z_M$, $B = X_B$: norm of the conditional expectation of $A$, the bound $\varepsilon_N$ of Proposition 2 where it applies, the largest exact second-order OTOC over all bit strings and the largest leading-order fourth-order OTOC. For $\mathbb{Z}_{12}$ and $N = 10$ the symmetry coincides with $U(1)$. For $S_3$ the operators $Z$ and $X$ are exactly centred, so that the bound is tested only by the operator $Y$ discussed in the text.

| group | $N$ | $\Vert E_{\mathcal{D}}[A] \Vert$ | $\varepsilon_N$ | $\max\lvert\mathbb{E}\, C^{(2)}\rvert$ | $\max\lvert C^{(4)}\rvert$ (leading) |
|---|---|---|---|---|---|
| $S_3$ | 6 | 0 | $4.1 \times 10^{-1}$ | $3.4 \times 10^{-4}$ | 0 |
| $S_3$ | 8 | 0 | $9.6 \times 10^{-2}$ | $2.2 \times 10^{-5}$ | 0 |
| $\mathbb{Z}_2$ | 10 | 0 | 0 | 0 | 0 |
| $\mathbb{Z}_3$ | 10 | $2.9 \times 10^{-3}$ | $5.9 \times 10^{-3}$ | $1.5 \times 10^{-3}$ | $7.3 \times 10^{-4}$ |
| $\mathbb{Z}_4$ | 10 | $6.2 \times 10^{-2}$ | $2.0 \times 10^{-1}$ | 0 | 0 |
| $\mathbb{Z}_6$ | 10 | $3.1 \times 10^{-1}$ | – | $1.3 \times 10^{-1}$ | $9.7 \times 10^{-2}$ |
| $\mathbb{Z}_{12}$ | 10 | $1.0 \times 10^{0}$ | – | $8.0 \times 10^{-1}$ | $8.7 \times 10^{-1}$ |

# Local circuits

The sector-wise Haar ensemble is an idealisation. Local symmetric gates do not generate all of $\mathcal{U}_G$ in general [23], but for $SU(2)$ two-qubit gates generate a group $\mathcal{G}$ that contains $\prod_j SU(m_j)$ [24]. This is enough for the mean OTOC:

**Lemma 2** (Relative phases do not matter)**.** *Let $\mathcal{G}$ be a closed group with $\prod_\lambda SU(m_\lambda) \subseteq \mathcal{G} \subseteq \mathcal{U}_G$ and suppose that at most one sector has $m_\lambda \leq 2k$. Then the Haar average of $C_\rho^{(2k)}$ over $\mathcal{G}$ equals the sector-wise Haar average $\mathbb{E}\, C_\rho^{(2k)}$, for all $A$, $B$ and $\rho$.*

For spin-$1/2$ chains the only sector with $m_j = 1$ is the largest spin, and the condition holds for $N \geq \max(5, 2k + 2)$; it cannot be dropped altogether, since $N = 5$, $k = 2$ (multiplicities $1,4,5$) violates it. A random circuit whose gates are drawn from a distribution that generates $\mathcal{G}$ converges to the Haar measure of $\mathcal{G}$ as its depth grows.

We tested this with random circuits of gates $\exp(-i\vartheta\,\mathrm{SWAP}_{ij})$, the only $SU(2)$-symmetric two-qubit gates up to a phase, with $\vartheta$ uniform in $[0,2\pi)$, on $N = 10$ qubits, either on random pairings of all qubits or as a one-dimensional brickwork. On hardware with a discrete fault-tolerant gate set these continuous-angle gates have to be compiled, at a cost set by the synthesis method [31]; here we take them as exact. Figure 2 shows the mean OTOC over 300 circuits as a function of depth for bit strings with $\mu = 0.4$. For all-to-all pairings the values at depth 128 agree with the sector-wise Haar prediction within statistical errors (largest deviation 1.5 standard errors over 8 comparisons); for the brickwork the approach is slower, as expected for diffusive spin transport, and the values agree at depth 512 (largest deviation 2.0 standard errors, 0.007 in absolute terms).

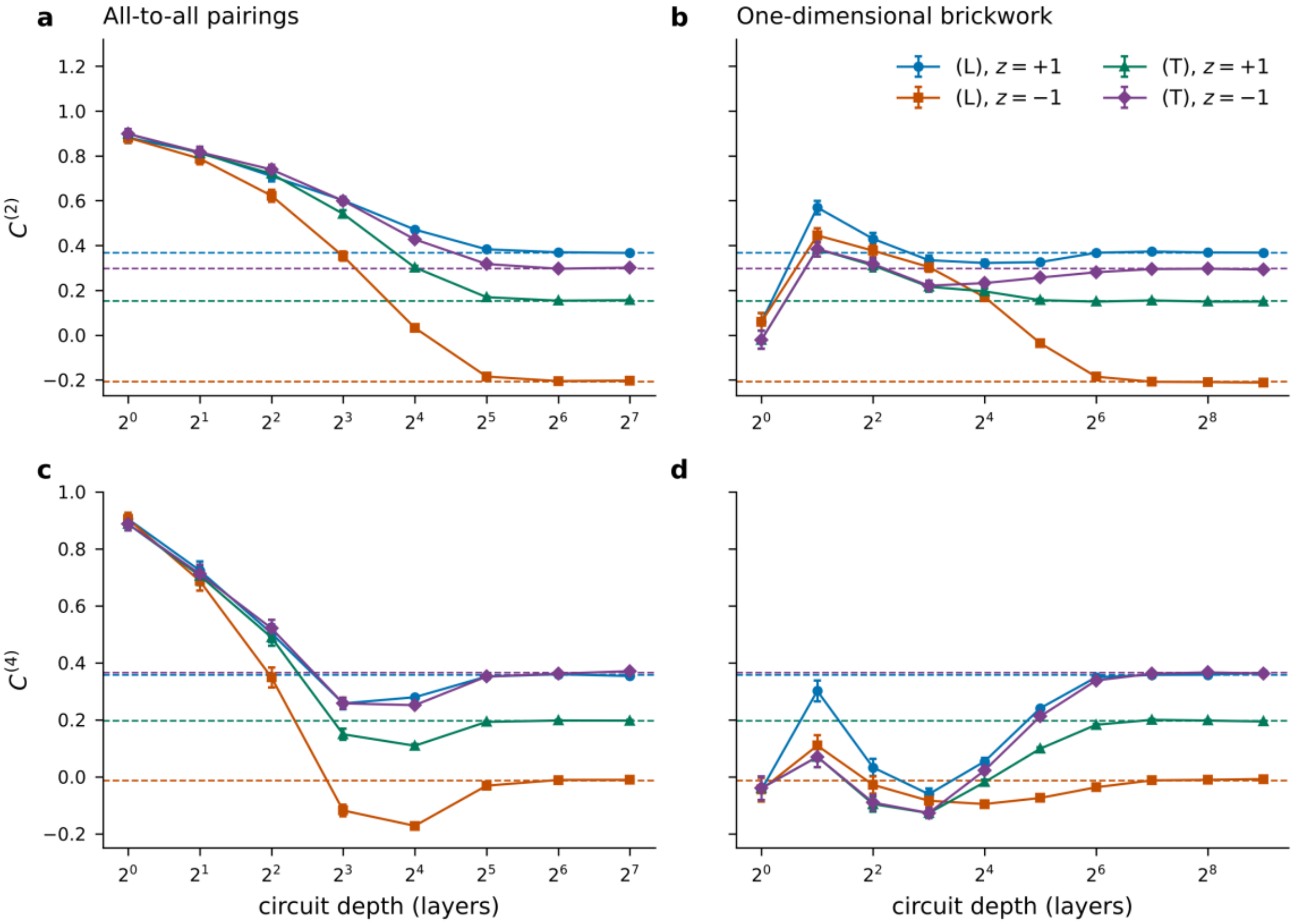

**Figure 2.** Local $SU(2)$-symmetric circuits approach the sector-wise Haar values. Mean of $C^{(2)}$ and $C^{(4)}$ over 300 random circuits of gates $\exp(-i\vartheta\,\mathrm{SWAP})$ on $N = 10$ qubits against circuit depth, for a bit string with $\mu = 0.4$ and both values $z = \pm 1$ of the measured bit. Dashed lines: predictions (exact for $k = 1$, leading order for $k = 2$). Configurations (L) and (T) are defined in Corollary 2. Error bars are standard errors over circuits.

## Numerical checks

All checks use the definitions above without adjustment; predictions and the comparison statistic (difference in units of the Monte Carlo standard error) were fixed before the runs. Operators $A$ and $B$ act on sites $0$ and $1$.

**Theorem 1.** For $N = 4$ and $N = 5$ we averaged the matrix $WAW$ over $2 \times 10^6$ and $1.2 \times 10^6$ samples of the sector-wise Haar ensemble. In the three cases with $\Delta \neq 0$ the Frobenius distance to the leading part of (6) is 0.041–0.109, which is 9–45 standard errors, while the distance to the full right-hand side is within the statistical error in all four cases (Table 3). The explicit remainder (18) agrees with (7) to $3 \times 10^{-17}$ for $N = 6,8$, and the closed forms of Corollary 2 agree with the operator expression to machine precision for $N = 6,8,10$.

**Table 3.** Test of Theorem 1 for $SU(2)$: Frobenius norm of the remainder $\Delta$, Frobenius distance of the Monte Carlo average of $WAW$ from the leading part and from the full right-hand side of (6), and the Monte Carlo standard error (Frobenius norm).

| $N$ | $A$ | $B$ | samples | $\Vert \Delta \Vert_F$ | to leading part | to full formula | std. error |
| --- | --- | --- | --- | --- | --- | --- | --- |
| 4 | $Z_0$ | $X_1$ | $2.0 \times 10^6$ | 0.0000 | 0.0026 | 0.0026 | 0.0027 |
| 4 | $Z_0$ | $Z_1$ | $2.0 \times 10^6$ | 0.1083 | 0.1089 | 0.0023 | 0.0024 |
| 5 | $Z_0$ | $X_1$ | $1.2 \times 10^6$ | 0.0408 | 0.0413 | 0.0047 | 0.0049 |
| 5 | $Z_0$ | $Z_1$ | $1.2 \times 10^6$ | 0.0727 | 0.0725 | 0.0043 | 0.0045 |

**Monte Carlo for $N = 8$ and $N = 10$.** We sampled 4000 and 2500 symmetric unitaries and evaluated $C^{(2)}$, $C^{(4)}$ and $C^{(6)}$ for six states (four bit strings and two states of definite total spin built from singlets and polarised spins) and four choices of axes: (L), (T), (P) and a generic non-orthogonal pair (G). For $k = 1$ the exact formula agrees with the data in all 48 comparisons (largest deviation 1.62 standard errors, root mean square 0.79). For $k = 2$ the leading-order formula $\mathrm{Tr}[\rho\, \Phi_4 A]$ agrees within 0.010 everywhere. The differences are statistically significant only for bit strings with two down spins, which have weight on sectors with $m_j \leq 9$; for all other states the deviations at $N = 10$ are below two standard errors (Table 4). This is the behaviour expected of a remainder of order $m^{-2}$. For $k = 3$ the pattern is the same, with differences up to 0.014. The large-$N$ closed form $F_k$ is a poor approximation at these sizes, since its corrections are of order $1/N$; they are quantified next.

**Table 4.** Sector-wise Haar Monte Carlo against theory for $SU(2)$. For each $N$ and order: number of comparisons, largest and root-mean-square deviation in units of the standard error, and largest absolute deviation. The reference is the exact formula for $k = 1$ and the leading-order formula for $k = 2,3$ ($k = 3$: bit strings only). “Two down” are the bit strings with two down spins, which have weight on the smallest sectors.

| $N$ | $k$ | states | comparisons | max. dev. ($\sigma$) | r.m.s. ($\sigma$) | max. $\vert$dev.$\vert$ |
| --- | --- | --- | --- | --- | --- | --- |
| 8 | 1 | two down | 8 | 1.62 | 1.05 | 0.0052 |
| 8 | 1 | others | 16 | 1.16 | 0.63 | 0.0022 |
| 8 | 2 | two down | 8 | 4.94 | 2.68 | 0.0101 |
| 8 | 2 | others | 16 | 1.99 | 1.16 | 0.0039 |
| 8 | 3 | two down | 8 | 7.49 | 3.30 | 0.0138 |
| 8 | 3 | others | 8 | 2.91 | 1.54 | 0.0045 |
| 10 | 1 | two down | 8 | 1.17 | 0.72 | 0.0024 |
| 10 | 1 | others | 16 | 1.44 | 0.81 | 0.0019 |
| 10 | 2 | two down | 8 | 2.81 | 1.65 | 0.0097 |
| 10 | 2 | others | 16 | 1.73 | 0.79 | 0.0024 |
| 10 | 3 | two down | 8 | 5.62 | 2.26 | 0.0111 |
| 10 | 3 | others | 8 | 1.48 | 0.71 | 0.0012 |

**Large $N$.** Because the multiplicity spaces enter the formulas only through their dimensions, $\mathrm{Tr}[\rho\, \Phi_{2k} A]$ can be evaluated for large $N$ in a reduced representation that keeps the two marked sites and the collective spin of the others (Appendix E); it reproduces the full computation at $N = 8,10$ to $1 \times 10^{-15}$. Table 5 shows the approach to $F_k$ at fixed $\mu = 1/2$: the difference is of order $1/N$, as Theorem 5 states, and multiplied by $N$ it stays between $-1.9$ and $1.1$ for $N$ from $8$ to $128$. Configuration (P) is special: $A$, $B$ and $S^z$ commute, the reduction of Proposition 1 is then exact, and the finite-$N$ value coincides with $F_k$ for bit strings. Table 6 gives predictions at the size of the experiment of Ref. [1], $N = 64$ with $14$ spins down.

Its fourth-order entries are leading-order values: the constants of Theorems 2 and 5 are too large to give an error estimate at this size, and the Monte Carlo test reaches $N = 10$.

**Table 5.** Approach to the large-$N$ closed form at $\mu = 1/2$ for bit strings: leading-order (in the multiplicities) fourth-order OTOC at finite $N$ and the limit $F_2$ of (31). The last column is $N\left(C^{(4)} - F_2\right)$ at the largest $N$.

| conf. | $z$ | $N = 8$ | $N = 16$ | $N = 32$ | $N = 64$ | $N = 128$ | $F_2$ | $N\left(C^{(4)} - F_2\right)$ |
|---|---|---|---|---|---|---|---|---|
| (L) | $+1$ | 0.3842 | 0.5077 | 0.5680 | 0.5971 | 0.6112 | 0.6250 | −1.77 |
| (L) | $-1$ | 0.0101 | −0.0555 | −0.0939 | −0.1111 | −0.1186 | −0.1250 | 0.82 |
| (T) | $+1$ | 0.2332 | 0.3310 | 0.3822 | 0.4091 | 0.4231 | 0.4375 | −1.84 |
| (T) | $-1$ | 0.4633 | 0.4748 | 0.4637 | 0.4528 | 0.4457 | 0.4375 | 1.05 |
| (P) | $+1$ | 0.6953 | 0.6953 | 0.6953 | 0.6953 | 0.6953 | 0.6953 | 0.00 |
| (P) | $-1$ | 0.0859 | 0.0859 | 0.0859 | 0.0859 | 0.0859 | 0.0859 | −0.00 |

**Table 6.** Predicted late-time OTOCs for $SU(2)$-symmetric circuits on $N = 64$ qubits, bit strings with 14 spins down ($\mu = 0.5625$): finite-$N$ values (exact for $k = 1$ up to a negligible remainder, leading order in the multiplicities for $k = 2$) and the large-$N$ closed forms. For configuration (L) the exact $U(1)$ values of Ref. [1] in the corresponding charge sector are given for comparison.

| conf. | $z$ | $C^{(2)}$ | $F_1$ | $C^{(4)}$ | $F_2$ | $U(1)$: $C^{(2)}$ | $U(1)$: $C^{(4)}$ |
|---|---|---|---|---|---|---|---|
| (L) | $+1$ | 0.5515 | 0.5625 | 0.6684 | 0.7009 | 0.5449 | 0.6674 |
| (L) | $-1$ | −0.5213 | −0.5625 | −0.0685 | −0.0681 | −0.5449 | −0.0735 |
| (T) | $+1$ | 0.3093 | 0.3164 | 0.4973 | 0.5327 | – | – |
| (T) | $-1$ | 0.3439 | 0.3164 | 0.5424 | 0.5327 | – | – |
| (P) | $+1$ | 0.7009 | 0.7009 | 0.7405 | 0.7405 | – | – |
| (P) | $-1$ | −0.0681 | −0.0681 | 0.0731 | 0.0731 | – | – |

# Signal size and classical cost

**Signal size.** By (30)–(32) the late-time signal is of order one exactly when the polarisation $|\vec{s}|$ is extensive. In the sector of total spin $j$ the multiplicity is $m_j = \binom{N}{N/2-j}\frac{2j+1}{N/2+j+1}$, so that $\log_2 m_j \approx N\,h(1/2 + j/N)$ with the binary entropy $h$: the same exponential trade-off between signal and Hilbert-space dimension as for a charge sector with $|\mu| = 2j/N$. At infinite temperature, or in sectors with $j = O\left(\sqrt{N}\right)$, the signal is only polynomially small (Corollary 3), in contrast to finite groups and to circuits without symmetry. What is new for a non-Abelian symmetry is the dependence on directions: the signal depends on the angles between the polarisation and the axes of $A$ and $B$, and a butterfly operator along the polarisation produces a signal $\beta^2$ that does not depend on the measured bit. Finally, the circuit-to-circuit standard deviation of $C^{(4)}$ in our Monte Carlo is 0.107 at $N = 8$ and 0.058 at $N = 10$ (medians), consistent with the $m^{-1/2}$ scale of Theorem 3 and of the $U(1)$ result of Ref. [1], although the bound of the theorem is far from these values at such sizes.

**Classical cost: model.** We estimate the cost of the sector state-vector method used as the classical baseline in Ref. [1]: the simulator stores one amplitude vector per populated sector, with 8 bytes per amplitude. For $U(1)$, $N = 64$ and $q = 50$ the populated dimension of the final segment of the fourth-order protocol is $D_{q-2} + D_q + D_{q+2} = 5.4 \times 10^{14}$, i.e. 4.3 PB, which reproduces the published figures ($5.4 \times 10^{14}$, 4.3 PB). We apply the same counting to $SU(2)$-symmetric circuits. The claim below is restricted to this class of methods; we make no statement about tensor networks, Pauli-path methods or algorithms specific to permutational circuits.

**Classical cost: result.** (i) *Bit strings.* A bit string with total $S^z = m$ has weight on every spin $j \geq |m|$, and $\sum_{j \geq |m|} m_j = \binom{N}{N/2-|m|}$. Hence a simulator that uses the full $SU(2)$ block structure stores exactly as many amplitudes as one that uses only the conservation of $S^z$: for configuration (L) on $N = 64$ with $14$ spins down both store $5.4 \times 10^{14}$ amplitudes. (ii) *States of definite spin.* For an input of definite spin $j = m = 18$ (fourteen singlets and $36$ polarised spins) the operators $A$ and $B$ populate the spins $j' \leq j + 4$ and three values of $S^z$. The populated dimension in the Schur basis is $5.4 \times 10^{14}$, the same as for a bit string to three digits, because the multiplicities fall off quickly with the spin and the sum is dominated by the sectors that are populated in either case; for inputs of small spin the reduction reaches a factor of two (Table 7). For a single sector the ratio of the charge-sector dimension to the multiplicity is $(N/2 + j + 1)/(2j + 1)$, here 1.38 and never more than $N/2 + 1$. (iii) *Gates.* In the computational basis the gate $\exp(-i\vartheta\, \mathrm{SWAP})$ couples each amplitude to one other and conserves $S^z$, so the charge-sector simulator applies unchanged; in a Schur basis only gates on neighbouring sites of the coupling order are sparse. We conclude that, for sector state-vector methods, a non-Abelian symmetry makes the problem neither easier nor harder than charge conservation at the same polarisation, up to a polynomial factor (Table 7). Classical algorithms that exploit the permutational structure of such circuits exist for restricted settings [25], and superpolynomial quantum speed-ups have been explored for equivariant algorithms with $SU(d)$ symmetry [26]; our estimate does not address them.

**Table 7.** Sector state-vector cost and signal for the fourth-order protocol, configuration (L), on bit strings with $N_\downarrow$ spins down: populated dimension of the final segment (identical for $U(1)$ and $SU(2)$ symmetry), memory at 8 bytes per amplitude, populated dimension for an input of definite spin $j = N/2 - N_\downarrow$ in the Schur basis, and the large-$N$ signal $F_2(z; \mu, 0)$.

| $N$ | $N_\downarrow$ | $\mu$ | bit string | memory | definite spin | $F_2(+1)$ | $F_2(-1)$ |
|---|---|---|---|---|---|---|---|
| 64 | 8 | 0.750 | $1.6 \times 10^{11}$ | 1.2 TB | $1.6 \times 10^{11}$ | 0.891 | 0.234 |
| 64 | 14 | 0.562 | $5.4 \times 10^{14}$ | 4.3 PB | $5.4 \times 10^{14}$ | 0.701 | −0.068 |
| 64 | 20 | 0.375 | $1.0 \times 10^{17}$ | 828.6 PB | $1.0 \times 10^{17}$ | 0.463 | −0.182 |
| 64 | 26 | 0.188 | $2.0 \times 10^{18}$ | 15.8 EB | $1.8 \times 10^{18}$ | 0.216 | −0.146 |
| 64 | 32 | 0.000 | $5.1 \times 10^{18}$ | 40.6 EB | $2.5 \times 10^{18}$ | 0.000 | 0.000 |
| 98 | 12 | 0.755 | $3.3 \times 10^{16}$ | 267.6 PB | $3.3 \times 10^{16}$ | 0.895 | 0.246 |
| 98 | 22 | 0.551 | $5.1 \times 10^{22}$ | $4.1 \times 10^{5}$ EB | $5.1 \times 10^{22}$ | 0.687 | −0.080 |
| 98 | 32 | 0.347 | $3.3 \times 10^{26}$ | $2.7 \times 10^{9}$ EB | $3.3 \times 10^{26}$ | 0.426 | −0.185 |
| 98 | 49 | 0.000 | $7.2 \times 10^{28}$ | $5.8 \times 10^{11}$ EB | $2.6 \times 10^{28}$ | 0.000 | 0.000 |

The mean late-time OTOC itself is classically trivial, since it is given by the closed forms above. As in the $U(1)$ case, the formulas are useful as a calibration of signal size and as a benchmark for error mitigation, while any claim of advantage must rest on circuit-specific values at intermediate depth.

# Discussion

**Summary.** Late-time OTOCs of symmetric circuits are governed by one object, the conditional expectation onto the symmetry algebra. At second order this is exact; at higher orders it is the leading term of an expansion in inverse multiplicities with a remainder of second order, and for spin chains it reduces further, as $N \to \infty$, to the scalar free probability of two symmetries. Single circuits of the ensemble stay close to the average when the state avoids small sectors. The charge-conserving formulas of Ref. [1] are the special case in which the butterfly operator has zero conditional expectation.

**Limitations.** (i) The constants in Theorems 2 and 5 are not explicit and the powers of $d$ and $\varrho$ in (13) are crude, so the theorems give the order of the remainders and not their size; the Monte Carlo data show deviations of up to 0.014 for states with weight on sectors of multiplicity below ten. (ii) The large-$N$ closed form has corrections of order $1/N$, which are 0.033 at $N = 64$ for the fourth-order OTOC in configuration (L); the finite-$N$ values require the reduced computation of Appendix E. (iii) Theorem 3 bounds the fluctuations from above and is vacuous for $SU(2)$ bit strings with $N \leq 17$; we have no formula for the variance. The fourth-order values at $N = 64$ in Table 6 are leading-order values without an error estimate. (iv) We did not derive the decomposition into diagonal and off-diagonal parts that Ref. [1] uses for $U(1)$. (v) The numerical tests reach ten qubits for the sector-wise Haar ensemble and for circuits. (vi) Convergence of local circuits is shown numerically and only for the mean; we give no depth bound. (vii) The cost model covers one class of classical methods.

**Open problems.** The exact variance of the OTOC in non-Abelian sectors, and explicit constants in Theorems 2 and 5. The extension of Theorem 6 to $SU(d)$: the reduction of Proposition 1 carries over, but the single-site state is then a general density matrix, the two free variables need not be symmetries, and no closed form is known to us. The depth at which local $SU(2)$-symmetric circuits reach the late-time values. And the classical complexity of circuits of $\exp(-i\vartheta\,\mathrm{SWAP})$ gates at intermediate depth, which decides whether such circuits are useful for advantage experiments.

**Use of AI tools.** The author used Claude (Anthropic) for literature search and code.

**Data and code.** The code that produces every number, table and figure of this paper, the raw results and a log of all runs accompany the paper.

**Table 8.** Status of the claims.

| Claim | Status | Evidence |
| --- | --- | --- |
| Exact second-order formula for any compact group (Theorem 1) | proved | Appendix A; Monte Carlo, Table 3 |
| Leading-order formula at all orders, error bound uniform in the number of sectors (Theorem 2) | proved; constant not evaluated | Appendix B; enumeration of leading terms; exact $U(1)$ formulas, Table 1; Monte Carlo, Table 4 |
| Concentration around the average (Theorem 3) | proved; upper bound, not tight | Appendix D |
| No leading-order signal for centred operators (Corollary 1) | proved | induction on the recursion |
| $SU(2)$ second order with explicit remainder (Theorem 4) | proved | Appendix A; numerical check to machine precision |
| Bit-string and infinite-temperature closed forms (Corollaries 2, 3) | proved, up to the stated remainder | numerical check for $N = 6,8,10$ |
| Classical limit of the leading-order formula (Proposition 1) | proved | Appendix C; large-$N$ evaluation, Table 5 |
| $F_k$ is the large-$N$ limit of the OTOC, error $O(1/N)$ (Theorem 5) | proved; constant not evaluated | Appendix C; Table 5; exact $U(1)$ values, Figure 1 |
| Closed form at all orders and $k \to \infty$ limit for free symmetries (Theorem 6) | proved, using the known law of two free projections | check against the non-crossing recursion |
| Exponentially small signal for finite groups (Proposition 2) | proved; above second order with constants that are not evaluated | Table 2 |
| Relative phases do not affect the mean (Lemma 2) | proved when at most one sector has $m_\lambda \leq 2k$ | circuits, Figure 2 |
| Local circuits reach the predicted values | numerical, $N = 10$ | Figure 2 |
| Classical cost unchanged up to a polynomial factor | estimate in a stated model | Table 7 |

# Appendix A. Proof of Theorem 1 and of the explicit remainder

Write $U_\lambda$ also for $\mathbf{1}_{V_\lambda} \otimes U_\lambda$ and $X_{\lambda\mu} = P_\lambda X P_\mu$. Inserting sector projectors,

$$WAW = \sum_{\lambda_1,\ldots,\lambda_4} U_{\lambda_4}^\dagger B_{\lambda_4\lambda_3} U_{\lambda_3} A_{\lambda_3\lambda_2} U_{\lambda_2}^\dagger B_{\lambda_2\lambda_1} U_{\lambda_1}. \tag{34}$$

The blocks are independent and $\mathbb{E}\, U_\lambda = 0$, so a term survives only if $\{\lambda_1, \lambda_3\} = \{\lambda_2, \lambda_4\}$ as multisets. There are three cases.

*(I)* $\lambda_2 = \lambda_3 = \mu \neq \lambda = \lambda_1 = \lambda_4$. By (3), $\mathbb{E}_{U_\mu}\left[U_\mu A_{\mu\mu} U_\mu^\dagger\right] = \bar{a} P_\mu$ and then $\mathbb{E}_{U_\lambda}\left[U_\lambda^\dagger B_{\lambda\mu} \bar{a} B_{\mu\lambda} U_\lambda\right] = P_\lambda E_{\mathcal{D}}\left[B P_\mu \bar{a} B\right]$. Summing over $\mu \neq \lambda$ and $\lambda$ gives $\eta_B(\bar{a}) - \sum_\lambda E_{\mathcal{D}}\left[B_\lambda \bar{a} B_\lambda\right]$.

*(II)* $\lambda_3 = \lambda_4 = \mu \neq \lambda = \lambda_1 = \lambda_2$. The two factors average separately to $\bar{b} P_\mu A P_\lambda \bar{b}$. Summing gives $\bar{b} A \bar{b} - \sum_\lambda \bar{b}\, A_\lambda \bar{b}$.

*(III) All four labels equal* $\lambda$. If $m_\lambda = 1$ the block $U_\lambda$ is a phase that cancels, and the term is $B_\lambda A_\lambda B_\lambda$; on such a sector $E_{\mathcal{D}}$ is the identity, so this equals $\bar{b} A_\lambda \bar{b} + E_{\mathcal{D}}[B_\lambda \bar{a} B_\lambda] - \bar{b}\bar{a}\bar{b} P_\lambda$. If $m = m_\lambda \geq 2$ we use the second moment of the Haar measure on $U(m)$ [19],

$$\mathbb{E}\left[U_{i_1 j_1} U_{i_2 j_2} \overline{U_{i_1' j_1'}}\, \overline{U_{i_2' j_2'}}\right] = \sum_{\sigma,\tau \in S_2} \delta_{i,\sigma(i')}\ \delta_{j,\tau(j')} \operatorname{Wg}(\sigma^{-1}\tau), \tag{35}$$

with $\operatorname{Wg}(e) = 1/(m^2 - 1)$ and $\operatorname{Wg}\big((12)\big) = -1/\big(m(m^2 - 1)\big)$. Regard $X = B_\lambda$ and $Y = A_\lambda$ as matrices over $M_\lambda$ whose entries are operators on $V_\lambda$; the Weingarten formula contracts only the indices of $M_\lambda$ and leaves the order of the $V_\lambda$-factors unchanged. With the unnormalised partial traces $\hat{x} = \mathrm{Tr}_M X$, $\hat{y} = \mathrm{Tr}_M Y$ the four pairs $(\sigma, \tau)$ give

$$\mathbb{E}\left[U^\dagger X U\, Y\, U^\dagger X U\right] = \frac{\hat{x} Y \hat{x} + \mathrm{Tr}_M[X \hat{y} X] \otimes \mathbf{1}}{m^2 - 1} - \frac{\hat{x}\hat{y}\hat{x} \otimes \mathbf{1} + \Xi_\lambda(Y)}{m(m^2 - 1)}. \tag{36}$$

Since $\hat{x} = m\bar{b}$, $\hat{y} = m\bar{a}$ and $\mathrm{Tr}_M[X\hat{y}X] \otimes \mathbf{1} = m^2 E_{\mathcal{D}}[B_\lambda \bar{a} B_\lambda]$ on the sector, this is

$$\frac{m^2}{m^2 - 1}\left(\bar{b} A_\lambda \bar{b} + E_{\mathcal{D}}[B_\lambda \bar{a} B_\lambda] - \bar{b}\bar{a}\bar{b} P_\lambda\right) - \frac{\Xi_\lambda(A_\lambda)}{m(m^2 - 1)}. \tag{37}$$

Adding (I)–(III) gives (6) with $\Delta_\lambda$ as in (7). Each of the three terms in the bracket of (7) has norm at most $\| A \| \| B \|^2$, and $\| \Xi_\lambda(Y) \| \leq m \| B \|^2 \| Y \|$ because it is a partial trace over an $m$-dimensional space, which proves (8). ▫

**Explicit remainder for spin-$1/2$ chains.** In the sector of spin $j$ the Wigner–Eckart theorem gives $B_j = J^b \otimes G_B$ and $A_j = J^a \otimes G_A$, where $J^c$ are the spin-$j$ matrices ($S^c = 2J^c$ on $V_j$) and $G_A, G_B$ act on $M_j$. Because $\vec{\sigma}_B$ commutes with the total spin of the other $N - 1$ sites, $G_B$ is diagonal in the decomposition $M_j = M_{j-1/2}^{(N-1)} \oplus M_{j+1/2}^{(N-1)}$, with eigenvalues $1/j$ and $-1/(j+1)$ by the projection theorem. Hence $\mathrm{tr} G_B = p_-/j - p_+/(j+1) = 2/N$ and $\mathrm{tr} G_B^2 - (\mathrm{tr} G_B)^2 = v_j$. Inserting the product forms into (7), with $\Xi_j(A_j) = \mathrm{Tr}(G_B^2)\, J^b J^a J^b \otimes G_A$, the bracket becomes $-v_j\, J^b J^a J^b \otimes (G_A - 2/N)$. Finally $\mathbf{1} \otimes G_A = P_j\, \vec{S} \cdot \vec{\sigma}_M / (2j(j+1))$, which gives (18).

# Appendix B. Proof of Theorem 2

**Step 1: Weingarten expansion.** Write the word as $W_1 g_1 W_2 \cdots g_{n-1} W_n$ with $W_i = U^\dagger B U$. A *sector path* assigns sectors $a_i, b_i$ to the $i$-th factor, which then contributes $U_{a_i}^\dagger B_{a_i b_i} U_{b_i}$ with $B_{ab} = P_a B P_b$, while $g_i$ contributes its block $P_{b_i} g_i P_{a_{i+1}}$. The projectors fix $a_1 = \lambda$ and $b_n = \lambda'$, consecutive sectors of a path are linked, and all its sectors lie in $\mathcal{N}$. The block $U_\mu$ occurs at the positions $I_\mu = \{i : b_i = \mu\}$ and $U_\mu^\dagger$ at $\{i : a_i = \mu\}$, and the average vanishes unless both sets have the same size $p_\mu \leq n$. Applying the Weingarten formula [19] to every block, the pairings of the row indices and of the column indices combine into two permutations $\sigma, \tau \in S_n$ that are *compatible* with the path, $b_i = a_{\sigma(i)} = a_{\tau(i)}$. The permutation $\sigma$ contracts the right multiplicity index of $B_{a_i b_i}$ with the left one of the $\sigma(i)$-th factor $B$, and $\tau$ contracts the left index of $g_i$ with the right index of $g_{\tau(i)-1}$, where $g_n$ and $g_0$ stand for the open input and output index. Thus the blocks of $B$ are contracted along the cycles of $\sigma$ and the gaps along the cycles of $\tau^{-1}\gamma$, $\gamma = (1\, 2 \cdots n)$, the cycle through $n$ remaining open. Compatibility says exactly that contracted indices belong to the same sector. The indices of the spaces $V_\mu$ are not contracted and keep the order of the word. Writing $D(\sigma, \tau)$ for the resulting operator, $\pi = \sigma^{-1}\tau$, which preserves each $I_\mu$, and $\pi_\mu$ for its restriction to $I_\mu$,

$$\mathbb{E}\,[\text{path term}] = \sum_{\sigma, \tau \text{ compatible}} \prod_\mu \mathrm{Wg}\left(\pi_\mu, m_\mu\right) D(\sigma, \tau). \tag{38}$$

**Step 2: bounds.** Let $|\pi|$ be the number of elements minus the number of cycles of a permutation and $\mathrm{Moeb}(\pi) = \prod_c (-1)^{|c|-1}\, \mathrm{Cat}_{|c|-1}$, the product over its cycles $c$ of signed Catalan numbers. For $\pi \in S_p$ the function $m^{p+|\pi|} \mathrm{Wg}(\pi, m)$ is rational in $m$ with poles only at the integers $|m| \leq p - 1$, hence finite for $m \geq p$, and equals $\mathrm{Moeb}(\pi) + O(m^{-2})$ as $m \to \infty$ [19]. Hence there are constants $w_n \geq 1$ and $w_n{}'$ such that for all $p \leq n$, $\pi \in S_p$ and integers $m \geq n$

$$\left|m^{p+|\pi|}\mathrm{Wg}(\pi,m)\right| \leq w_n, \qquad \left|m^{p+|\pi|}\mathrm{Wg}(\pi,m) - \mathrm{Moeb}(\pi)\right| \leq \frac{w_n{}'}{m^2}. \tag{39}$$

To bound $D(\sigma,\tau)$ expand each of the $2n-1$ blocks in matrix units of the spaces $V$, $X = \sum_{u,v} |u\rangle\langle v| \otimes x^{uv}$ with $\| x^{uv} \| \leq \| X \| \leq 1$. Each of the at most $d^{4n-2}$ resulting terms is a matrix unit of the spaces $V$, or zero, times a product of traces of composable products of the matrices $x$, one trace for each closed cycle, times one open product of norm at most one. The trace of a composable product of contractions is at most the smallest dimension it passes through, which is at most $\varrho\, m_*$. Therefore

$$\| D(\sigma,\tau) \| \leq d^{4n-2}\, (\varrho\, m_*)^{c(\sigma,\tau)}, \qquad c(\sigma,\tau) = 2n - 1 - |\sigma| - |\tau^{-1}\gamma|, \tag{40}$$

where $c(\sigma,\tau)$ is the number of closed cycles. Since $\sum_\mu \left(p_\mu + |\pi_\mu|\right) = n + |\pi|$ and at most $n$ sectors have $p_\mu > 0$, a term of (38) is bounded by $w_n^n\, d^{4n-2} \varrho^{2n-1}\, m_*^{n-1-(|\sigma|+|\pi|+|\tau^{-1}\gamma|)}$. Because $\sigma \cdot \sigma^{-1}\tau \cdot \tau^{-1}\gamma = \gamma$ and $|\gamma| = n-1$, the exponent is at most zero, with equality exactly for the *geodesic* pairs, and it is even since the sign of a permutation $\pi$ is $(-1)^{|\pi|}$ [17]. Therefore every non-geodesic term is at most $w_n^n d^{4n-2} \varrho^{2n-1}/m_*^2$, and by the second bound in (39) replacing the Weingarten functions of a geodesic term by their leading parts changes it by at most $n\, w_n^{n-1} w_n{}'\, d^{4n-2} \varrho^{2n-1}/m_*^2$. There are at most $(n!)^2$ pairs and at most $\Delta^{2n-2}$ paths between two given sectors. Hence, with $C_n = (n!)^2 (w_n^n + n\, w_n^{n-1} w_n{}')$ and with the sum of the leading parts of the geodesic terms,

$$\Lambda_n = \sum_{\text{paths}} \; \sum_{\substack{\sigma,\tau \text{ geodesic,} \\ \text{compatible}}} \; \prod_\mu \frac{\mathrm{Moeb}(\pi_\mu)}{m_\mu^{p_\mu + |\pi_\mu|}}\, D(\sigma,\tau), \tag{41}$$

we have

$$\| P_\lambda\, \mathbb{E}\, [W g_1 \cdots W]\, P_{\lambda'} - \Lambda_n \| \leq \frac{C_n\, \Delta^{2n-2} d^{4n-2} \varrho^{2n-1}}{m_*^2}. \tag{42}$$

It remains to show that $\Lambda_n = P_\lambda \Phi_n P_{\lambda'}$.

**Step 3: geodesic terms are nested conditional expectations.** For a geodesic pair, $\sigma$ and $\tau$ are non-crossing partitions of $\{1, \ldots, n\}$ with $\sigma \leq \tau$, their cycles are increasing, the cycles of $\tau^{-1}\gamma$ are the blocks of the Kreweras complement $K(\tau)$, and $\sigma \cup K(\tau)$ is a non-crossing partition of the $2n$ letters $B_1, g_1, \ldots, B_n, g_n$ in cyclic order, where $g_n$ is the open slot [17]. Within each block the multiplicity indices are contracted between cyclically consecutive letters of the block. Initially no two neighbouring letters belong to the same block, because the two types alternate. A non-crossing partition of a cycle with more than one block has at least two blocks that are intervals, so there is an interval block other than that of $g_n$; by the previous sentence it is a single letter $x$, whose two multiplicity indices are contracted with each other. Replace $x$ by its partial trace over the multiplicity space. The result acts on $V$ only and is absorbed into a neighbouring letter; if the two neighbours of $x$ belong to the same block they have become consecutive in it and are multiplied. The shorter word again carries a non-crossing partition in which no two neighbours share a block, and the step is repeated until only the block of $g_n$ is left, which gives the open product. This expresses $D(\sigma,\tau)$ by nested unnormalised partial traces, one for each closed cycle, and the letters of a block are multiplied in the order of the word.

Next we compare normalisations. Say that a closed cycle *closes in* the sector in which its trace is taken, that is, the sector of the left index of its first letter. A cycle of $\sigma$ with largest element $l$ closes in $b_l$. Let $T = \{t_1 < \cdots < t_s\}$ be a block of $\tau$. Since $\tau^{-1}\gamma$ maps $t_{r+1} - 1$ to $t_r$, the closed cycles of $\tau^{-1}\gamma$ are in bijection with the pairs $(T, r)$, $r < s$: the cycle of the pair contains the gaps $g_{t_r}$ and $g_{t_{r+1}-1}$ and no smaller one, and closes in $b_{t_r}$. Hence the number of closed cycles that close in $\mu$ is the number of $i \in I_\mu$ that are largest in their cycle of $\sigma$ plus the number of $i \in I_\mu$ that are not largest in their block of $\tau$. On the other hand, the cycles of $\pi = \sigma^{-1}\tau$ inside $T$ are the blocks of the Kreweras complement of $\sigma$ restricted to $T$. For $i \in T$ that is not largest in its cycle of $\sigma$, the cycle of $\pi$ through $i$ consists of $i$ and of the largest elements of the cycles of $\sigma$ nested directly between $i$ and $\sigma(i)$; the one remaining cycle of $\pi$ in $T$ consists of the largest elements of the outermost cycles of $\sigma$ in $T$ and contains $t_s$. So every cycle of $\pi$ contains exactly one element that is either not largest in its cycle of $\sigma$ or largest in its block of $\tau$, and the two properties exclude each other. Counting the elements of $I_\mu$ accordingly, the number of cycles of $\pi_\mu$ is the number of $i \in I_\mu$ that are not largest in their cycle of $\sigma$ plus the number that are largest in their block of $\tau$. Adding the two counts, the number of closed cycles that close in $\mu$ is $2p_\mu$ minus the number of cycles of $\pi_\mu$, which is $p_\mu + |\pi_\mu|$. Hence the factor $\prod_\mu m_\mu^{-(p_\mu + |\pi_\mu|)}$ supplies exactly one factor $1/m_\mu$ for every partial trace over $M_\mu$. A normalised partial trace of a block that maps a sector to itself is a component of $E_{\mathcal{D}}$ by (3), and the sum over compatible paths is the sum over all intermediate sectors in the products, with the condition that every traced product returns to its sector. So the geodesic pair $(\sigma, \tau)$ contributes $\mathrm{Moeb}(\sigma^{-1}\tau)$ times the block $(\lambda, \lambda')$ of the nested expression $\mathcal{E}(\sigma, \tau)$, in which the full operators are multiplied along the blocks of $\sigma \cup K(\tau)$ and every closed block is replaced by its conditional expectation $E_{\mathcal{D}}$, innermost first.

**Step 4: cumulants.** $\mathrm{Moeb}(\sigma^{-1}\tau)$ is the Möbius function of the lattice of non-crossing partitions on the interval $[\sigma, \tau]$, and it is the product over the blocks $T$ of $\tau$ of the Möbius functions for $\sigma$ restricted to $T$ [17]. The expression $\mathcal{E}(\sigma, \tau)$ is multilinear in the contributions of the blocks, so the sum over $\sigma \leq \tau$ can be carried out block by block, starting with the innermost blocks of $\tau$. For a block $T$ whose gaps have already been evaluated to elements $d_r \in \mathcal{D}$, the sum over $\sigma$ restricted to $T$ is, by the definition of operator-valued cumulants through Möbius inversion of nested moments [15], which is equivalent to the recursion (10) because that recursion is the moment–cumulant formula $m_n = \sum_\tau \kappa_\tau$ summed over the block of the first factor (see Lecture 11 of Ref. [17] for the scalar case), the cumulant $\kappa_{|T|}(d_1, \ldots, d_{|T|-1})$. Summing then over $\tau$ and organising the sum by the block of $\tau$ that contains the first factor gives the recursion (11): the gap blocks between consecutive elements of the first block give the arguments $D_r$, the open block gives $T$, and the same reorganisation applied to gaps in $\mathcal{D}$ gives (10). Hence $\Lambda_n = P_\lambda \Phi_n P_{\lambda'}$, and (42) is the claim. As an independent check we evaluated $\Lambda_n$ from its definition, summed over all pairs of sectors, and $\Phi_n$ from the recursion for random operators with two or three sectors, $d_\lambda \leq 3$ and $n = 2,3,4$; the relative difference is at most $7 \times 10^{-15}$. ▫

# Appendix C. Proofs of Proposition 1, Theorem 5 and Theorem 6

**Proof of Proposition 1.** Write $\hat{s}_a = S^a/N$ and $\hat{s}_b = S^b/N$; both have norm at most one. Consider non-commutative polynomials in $A$, $B$, $\hat{s}_a$, $\hat{s}_b$ whose degree and coefficients are bounded in terms of $k$. The *symbol* of such a polynomial is obtained by treating $\hat{s}_a, \hat{s}_b$ as commuting real variables $s_a, s_b$; it is a polynomial in $(s_a, s_b)$ with values in the span of $\mathbf{1}$, $A$, $B$ and $AB$. Three facts hold. (i) Because $\| [S^c/N, \sigma_i^{c'}] \| \leq 2/N$ and $\| [S^c/N, S^{c'}/N] \| \leq 2/N$, two such polynomials with the same symbol define operators that differ by $O(1/N)$, and the symbol of a product is the product of the symbols. (ii) By Lemma 1, $E_{\mathcal{D}}[A] = \hat{s}_a$ and $E_{\mathcal{D}}[B] = \hat{s}_b$, and by the same permutation argument for pairs of sites

$$E_{\mathcal{D}}[AB] = \sum_{c,c'} a_c \, b_{c'} \, \frac{S^c S^{c'} - \delta_{cc'} N - i \sum_e \varepsilon_{cc'e} \, S^e}{N(N-1)} = \hat{s}_a \hat{s}_b + O(1/N). \tag{43}$$

Since $E_{\mathcal{D}}$ is a contraction and a $\mathcal{D}$-bimodule map and $\hat{s}_a, \hat{s}_b \in \mathcal{D}$, it follows with (i) that $E_{\mathcal{D}}$ maps a polynomial to a polynomial, up to $O(1/N)$, whose symbol is obtained by applying to the two-site part the product state with single-site density matrix $1/2\,(\mathbf{1} + \vec{s} \cdot \vec{\sigma})$, $a \cdot \vec{s} = s_a$, $b \cdot \vec{s} = s_b$. (iii) The recursions (10) and (11) consist of a number of products, sums and applications of $E_{\mathcal{D}}$ that depends only on $k$. By induction over the recursions, $\Phi_{2k}(A, \ldots, A)A$ differs by $O(1/N)$ from any polynomial whose symbol is produced by the same recursions at the level of symbols, where $E_{\mathcal{D}}$ is replaced by the product state. At fixed $(s_a, s_b)$ these are the moment–cumulant recursions of scalar free probability for a symmetry $w$ with $\tau(w) = s_b$, represented by $B$, that is free from the algebra of $\mathsf{a}$ with $\tau(\mathsf{a}) = s_a$, represented by $A$; they compute the conditional expectation of $(w\mathsf{a})^{2k-1}w$ onto the algebra of $\mathsf{a}$ [17], which is spanned by $\mathbf{1}$ and $\mathsf{a}$ and whose coefficients are polynomials in $(s_a, s_b)$. Multiplying by $\mathsf{a}$ gives (25). ▫

**Proof of Theorem 5.** Constants $c, c', C_1, \ldots$ depend only on $k$ and $\delta$. Let $\psi$ be the product state, with $n_+$ spins along $\hat{n}$ and $n_-$ along $-\hat{n}$, $n_\pm \geq \delta N$, and write $r = N/2 - j$ for the sector of spin $j$, so that $m_j = \binom{N}{r}\frac{N-2r+1}{N-r+1}$. The projectors $P_j$ commute with global rotations and with permutations of the sites, so the weight of $\psi$ on spin $j$ is that of any bit string with $n_-$ spins down, $m_j / \binom{N}{n_-} \leq \binom{N}{r} / \binom{N}{n_0}$ with $n_0 = \min(n_+, n_-)$, and it vanishes for $r > n_0$. Let $\eta = \delta/2$. We may assume that $N \geq N_0$ for a constant $N_0 \geq 16k/\delta$ that depends only on $k$ and $\delta$, since for smaller $N$ the claim holds after enlarging $C$; then $\eta N + 4k \leq 3/4\,\delta N$. Since $n_0 \geq \delta N$, the total weight on the sectors with $r < \eta N + 4k$ is then at most $e^{-cN}$, and every sector with $\eta N \leq r \leq N/2$ has $m_j \geq e^{c'N}/(N+1)$. Split $\psi = \psi_1 + \psi_2$, where $\psi_2$ is the component on the sectors with $r < \eta N + 4k$, and let $O = \mathbb{E}\,[(WA)^{2k-1}W]$, so that $\mathbb{E}\,C^{(2k)} = \langle\psi|OA|\psi\rangle$ and $\| O \| \leq 1$. Replacing $\psi$ by $\psi_1$ on both sides changes this by at most $2e^{-cN/2}$. The operators $A$ and $B$ change the spin by at most one, so $\Delta = 3$, and all sector paths with $4k - 1$ links that start in the support of $\psi_1$ or of $A\psi_1$ stay in sectors with $r \geq \eta N$. For these sectors $d \leq N + 1$, and since $m_j/m_{j'} \leq 3N$ for neighbouring spins, $\varrho \leq (3N)^{8k}$. Each sector is joined by such paths to at most $8k - 1$ sectors, itself included. By Theorem 2 with $n = 2k$ and the remark after it, $|\langle\psi_1|\big(O - \Phi_{2k}(A, \ldots, A)\big)A|\psi_1\rangle| \leq C_1 N^{C_2} e^{-2c'N}$. By Proposition 1, $\Phi_{2k}(A, \ldots, A)A$ may be replaced by $c_0^{(k)}(\hat{s}_a, \hat{s}_b) + c_1^{(k)}(\hat{s}_a, \hat{s}_b)A$ at a cost $O(1/N)$, and then $\psi_1$ by $\psi$ again at a cost $O\big(e^{-cN/2}\big)$. Finally let $\hat{s}_c = s_c + \delta_c$ with $s_c = \langle\psi|\hat{s}_c|\psi\rangle$ for $c \in \{a, b\}$, so that $s_a = \alpha$ and $s_b = \beta$. For a product state $\langle\psi|\delta_c|\psi\rangle = 0$ and $\| \delta_c\psi \|^2 \leq 1/N$, and $|\langle\psi|\delta_c A|\psi\rangle| \leq 2/N$, because only the site $M$ contributes. Expand the polynomials in $\delta_a, \delta_b$. The terms without $\delta$ give $c_0^{(k)}(\alpha, \beta) + c_1^{(k)}(\alpha, \beta)\langle A\rangle = F_k(z; \alpha, \beta)$. The terms with one factor $\delta_c$ are $O(1/N)$ by the two identities just stated. In a term with two or more factors, move one factor to the far left and one to the far right, past $A$ if necessary, at a cost $O(1/N)$ for each commutation; the term is then bounded by a constant times $\| \delta_c\psi \| \, \| \delta_{c'}\psi \| \leq 1/N$. Collecting the errors gives (27). ▫

**Proof of Theorem 6.** Let $p = (1 + w)/2$ and $q = (1 + \mathsf{a})/2$, projections with $\tau(p) = (1 + \beta)/2$ and $\tau(q) = (1 + \alpha)/2$. By Halmos’ two-projection theorem the algebra generated by $p$ and $q$ is the direct sum of at most four pieces on which $(w, \mathsf{a}) = (\pm 1, \pm 1)$ and a generic part isomorphic to $2 \times 2$ matrices over a commutative algebra, on which

$$w = \begin{pmatrix} 1 & 0 \\ 0 & -1 \end{pmatrix}, \qquad \mathsf{a} = \begin{pmatrix} \cos 2\varphi & \sin 2\varphi \\ \sin 2\varphi & -\cos 2\varphi \end{pmatrix}, \qquad w\mathsf{a} = \begin{pmatrix} \cos 2\varphi & \sin 2\varphi \\ -\sin 2\varphi & \cos 2\varphi \end{pmatrix}, \tag{44}$$

with $0 < \varphi < \pi/2$ and $\cos^2\varphi$ the corresponding point of the spectrum of $pqp$. On the generic part the normalised $2 \times 2$ trace of $(w\mathsf{a})^n$ is $\cos 2n\varphi = T_n(\cos 2\varphi)$ and that of $(w\mathsf{a})^n w$ is zero. For free projections the four pieces have traces $\max(0, \pm(\alpha + \beta)/2)$ for $(w, \mathsf{a}) = (\pm 1, \pm 1)$ and $\max(0, \pm(\beta - \alpha)/2)$ for $(\pm 1, \mp 1)$, and the spectral measure of $pqp$ on the generic part has the density $\sqrt{(t_+ - t)(t - t_-)}/\big(2\pi t(1 - t)\big)$ on $[t_-, t_+]$, $t_\pm = 1/2\left(1 - \alpha\beta \pm \sqrt{(1 - \alpha^2)(1 - \beta^2)}\right)$ [21, 22]. The generic part has twice the trace of its $p$-component. With $x = 2t - 1 = \cos 2\varphi$ this gives (28). We checked (28) against the non-crossing recursion for $n = 2,4,6$ at $120$ random pairs $(\alpha, \beta)$; the largest difference is $7 \times 10^{-13}$.

Write the conditional expectation of $(w\mathsf{a})^{2k}$ onto the algebra of $\mathsf{a}$ as $c_0 + c_1\mathsf{a}$. Taking the trace gives $c_0 + c_1\alpha = m_{2k}$. Multiplying by $\mathsf{a}$ first gives $c_0\alpha + c_1 = \tau\big((w\mathsf{a})^{2k-1}w\big)$, which receives no contribution from the generic part and the value $1/2\,(\alpha + \beta) + 1/2\,(\alpha - \beta) = \alpha$ from the four pieces. Solving the two equations gives (29). The polynomials (30) and (31) follow from $m_2 = \alpha^2 + \beta^2 - \alpha^2\beta^2$ and the corresponding expression for $m_4$, obtained from the recursion by computer algebra. Finally, the continuous part of the measure is integrable, so its contribution to $m_{2k}$ tends to zero by the Riemann–Lebesgue lemma, and the atoms give $1/2\,|\alpha + \beta| + 1/2\,|\alpha - \beta| = \max(|\alpha|, |\beta|)$. ▫

# Appendix D. Proofs for finite groups, local circuits and concentration

**Proof of Proposition 2.** For $v, v'$ in an orthonormal basis of $V_\lambda$ in which $g \mapsto D^\lambda(g)$ are the representation matrices, $|v'\rangle\langle v| \otimes \mathbf{1}_{M_\lambda} = \frac{d_\lambda}{|G|}\sum_g \overline{D^\lambda_{v'v}(g)}\, R(g)$. By (3),

$$\langle v|\, E_{\mathcal{D}}[O_i]\, |v'\rangle = \frac{d_\lambda}{|G|\, m_\lambda} \sum_{g \in G} \overline{D^\lambda_{v'v}(g)}\ \operatorname{Tr}[r(g)O]\ \chi_r(g)^{N-1}. \tag{45}$$

For $g \in Z_r$ the factor $\operatorname{Tr}[r(g)O]$ is proportional to $\operatorname{Tr} O = 0$. For the other elements $|\operatorname{Tr}[r(g)O]| \leq d \parallel O \parallel$ and $|\chi_r(g)| \leq \theta d$, so each matrix element is at most $d_\lambda d^N \theta^{N-1} \parallel O \parallel / m_\lambda$. The elements of $Z_r$ act on $\mathcal{H}$ as scalars, so every sector that occurs has the same central character, and $m_\lambda = \frac{1}{|G|}\sum_g \overline{\chi_\lambda(g)}\, \chi_r(g)^N \geq \frac{d_\lambda d^N}{|G|}(|Z_r| - |G|\theta^N)$. The operator norm of a $d_\lambda \times d_\lambda$ matrix is at most $d_\lambda$ times its largest entry, which gives (33). The bound on $\mathbb{E}\, C^{(2)}$ follows from (9), $\parallel \eta_B(\bar{a}) \parallel \leq \parallel \bar{a} \parallel \parallel B \parallel^2$ and (8). ▫

**Proof of Lemma 2.** The group $\prod_\lambda SU(m_\lambda)$ is normal in $\mathcal{U}_G$, and $\mathcal{G}$ is the preimage of a closed subgroup $T'$ of the torus $\mathcal{U}_G / \prod_\lambda SU(m_\lambda)$. Expand $C_\rho^{(2k)}$ into monomials in the matrix elements of the blocks; a monomial has degree $p_\lambda$ in $U_\lambda$ and $q_\lambda$ in $\overline{U_\lambda}$ with $p_\lambda, q_\lambda \leq 2k$ and $\sum_\lambda p_\lambda = \sum_\lambda q_\lambda = 2k$. The Haar integral over $\mathcal{G}$ is an integral over $T'$ of integrals over $\prod_\lambda SU(m_\lambda)$. The centre of $SU(m_\lambda)$ multiplies the monomial by a phase $\omega^{p_\lambda - q_\lambda}$ with $\omega^{m_\lambda} = 1$, so the inner integral vanishes unless $m_\lambda$ divides $p_\lambda - q_\lambda$, which for $m_\lambda > 2k$ means $p_\lambda = q_\lambda$. If one sector has $m_\lambda \leq 2k$, its degrees are then equal as well, because the totals agree. A balanced monomial is invariant under all phases, so its integrals over $SU(m_\lambda)$ and $U(m_\lambda)$ coincide and the integral over $T'$ is trivial. An unbalanced monomial is unbalanced in at least one sector with $m_\lambda > 2k$ and vanishes for both measures. ▫

**Proof of Theorem 3.** The function $f(U) = C_\rho^{(2k)}(U)$ is a polynomial in the entries of the blocks $U_\lambda$ and contains $2k$ factors $U^\dagger$ and $2k$ factors $U$. Let $U, U' \in \mathcal{U}_G$ and replace these $4k$ factors one at a time. The $t$-th step changes the value by $\operatorname{Tr}[\rho\, X_t\, \Theta\, Y_t]$, where $X_t$ and $Y_t$ are products of contractions, $\Theta = \oplus_\lambda \mathbf{1} \otimes \Theta_\lambda$ and $\Theta_\lambda$ is $U_\lambda - U_\lambda{}'$ or its adjoint. By the Cauchy–Schwarz inequality for the Hilbert–Schmidt inner product,

$$\begin{aligned} |\operatorname{Tr}[\rho X_t \Theta Y_t]| \leq \sum_\lambda \parallel \Theta_\lambda \parallel\, x_{\lambda t}\, y_{\lambda t}, \qquad x_{\lambda t}^2 = \operatorname{Tr}\big[\rho X_t P_\lambda X_t^\dagger\big], \quad y_{\lambda t}^2 & \\ = \operatorname{Tr}\big[\rho\, Y_t^\dagger P_\lambda Y_t\big]. & \end{aligned} \tag{46}$$

Two bounds hold. First, $\sum_\lambda x_{\lambda t}^2 = \operatorname{Tr}\big[\rho X_t X_t^\dagger\big] \leq 1$ and $y_{\lambda t} \leq 1$. Second, $X_t$ and $Y_t$ contain at most $4k$ factors $A$, $B$ and otherwise block-diagonal unitaries, so that $P_\lambda Y_t = P_\lambda Y_t P_{N(\lambda)}$ and $X_t P_\lambda = P_{N(\lambda)} X_t P_\lambda$, which gives $x_{\lambda t}^2 \le w_\lambda$ and $y_{\lambda t}^2 \le w_\lambda$. Let $|\nabla_\lambda f|$ be the norm of the gradient of $f$ in the variable $U_\lambda$ with respect to the Hilbert–Schmidt metric. Since the operator norm is at most the Hilbert–Schmidt norm, (46) gives $|\nabla_\lambda f| \le \sum_t x_{\lambda t}\, y_{\lambda t}$ with $X_t$, $Y_t$ evaluated at $U$, and therefore, at every $U$,

$$\sum_\lambda \frac{6}{m_\lambda}\, |\nabla_\lambda f|^2 \;\le\; 96\, k^2 \min\left\{ \sum_\lambda \frac{w_\lambda^2}{m_\lambda},\ \max_{\lambda:\, w_\lambda > 0} \frac{1}{m_\lambda} \right\} = \sigma_k^2. \tag{47}$$

The first bound follows from $|\nabla_\lambda f| \le 4k\, w_\lambda$, the second from $(\sum_t x_{\lambda t}\, y_{\lambda t})^2 \le 4k \sum_t x_{\lambda t}^2$ and the sum over $\lambda$. The same bounds hold for the real and the imaginary part of $f$. The group $U(m)$ with its Haar measure and the Hilbert–Schmidt metric satisfies a logarithmic Sobolev inequality with constant $6/m$ [27]. Logarithmic Sobolev inequalities tensorise, so that the product measure satisfies $\mathrm{Ent}(F^2) \le 2 \sum_\lambda \frac{6}{m_\lambda} \mathbb{E}|\nabla_\lambda F|^2$; this implies the Poincaré inequality $\mathrm{Var}\, F \le \sum_\lambda \frac{6}{m_\lambda} \mathbb{E}|\nabla_\lambda F|^2$ and, by the Herbst argument, the tail bound $\mathbb{P}(F - \mathbb{E}F \ge t) \le \exp\left(-t^2/(2\sigma^2)\right)$ for every real $F$ with $\sum_\lambda \frac{6}{m_\lambda} |\nabla_\lambda F|^2 \le \sigma^2$ [28]. With (47) this is (15). ▫

## Appendix E. Reduced representation for large $N$

For $A = a \cdot \vec{\sigma}_M$ and $B = b \cdot \vec{\sigma}_B$ every operator that enters $\Phi_n$ lies in the algebra generated by $\vec{\sigma}_M$, $\vec{\sigma}_B$ and the total spin of the other $n = N - 2$ sites. Decompose those sites as $\bigoplus_{j'} V_{j'} \otimes M_{j'}^{(n)}$. Each operator of the algebra has the form $\bigoplus_{j'} O_{j'} \otimes \mathbf{1}$ with $O_{j'}$ acting on $V_{j'} \otimes \mathbb{C}^2 \otimes \mathbb{C}^2$, a space of dimension $4(2j' + 1)$. Coupling the three spins decomposes this space into copies of $V_j$ with $j \in \{j' - 1, j', j', j' + 1\}$; let $T_{j',\gamma} : V_j \to V_{j'} \otimes \mathbb{C}^2 \otimes \mathbb{C}^2$ be the corresponding isometries in the standard bases. Then

$$E_{\mathcal{D}}[O]|_{V_j} = \frac{1}{m_j^{(N)}} \sum_{j',\gamma} m_{j'}^{(n)}\ T_{j',\gamma}^\dagger\, O_{j'}\, T_{j',\gamma}, \tag{48}$$

so that the multiplicity spaces enter only through their dimensions. A computational-basis state with $n_\uparrow$ up and $n_\downarrow$ down spins on the unmarked sites has weight $(2j' + 1)\, n_\uparrow!\; n_\downarrow! / \left( (n/2 + j' + 1)!\; (n/2 - j')! \right)$ in block $j'$ and is there the state $|j', 1/2\,(n_\uparrow - n_\downarrow)\rangle$. With these two ingredients $\mathrm{Tr}[\rho\, \Phi_{2k} A]$ is evaluated exactly in $N$ at a cost polynomial in $N$.